\documentclass[aps,prd,nofootinbib,twocolumn,superscriptaddress,floatfix,notitlepage]{revtex4-2}

\usepackage{graphicx}
\usepackage{tikz}
\usetikzlibrary{positioning,arrows.meta,calc,decorations.pathmorphing}
\usepackage{amsmath,amsfonts,amssymb}
\usepackage{xcolor}
\usepackage{verbatim}
\usepackage{enumitem}
\usepackage{aas_macros}
\usepackage[breaklinks,colorlinks,urlcolor=blue,citecolor=blue,linkcolor=magenta]{hyperref}

\newcommand{\td}{{\rm d}}

\newcommand{\be}{\begin{equation}}
\newcommand{\ee}{\end{equation}}
\newcommand{\bea}{\begin{equation} \begin{aligned}}
\newcommand{\eea}{\end{aligned} \end{equation}}
\def\lsim{\mathrel{\raise.3ex\hbox{$<$\kern-.75em\lower1ex\hbox{$\sim$}}}}
\def\gsim{\mathrel{\raise.3ex\hbox{$>$\kern-.75em\lower1ex\hbox{$\sim$}}}}

\newcommand{\fitXiTwoPost}{0.046^{+0.018}_{-0.017}}

\newcommand{\fitXiTwoRow}{$0.046^{+0.018}_{-0.017}$ & $0.05$}
\newcommand{\fitLogFBHcRow}{$-1.98^{+0.22}_{-0.26}$ & $-1.95$}
\newcommand{\fitLogEpsCRow}{$-3.77^{+0.40}_{-0.52}$ & $-3.75$}
\newcommand{\fitPBHRow}{$0.68^{+0.20}_{-0.23}$ & $0.7$}
\newcommand{\fitLogFthrRow}{$0.29^{+0.18}_{-0.21}$ & $0.32$}
\newcommand{\fitZSeedRow}{$26^{+10}_{-8}$ & $22$}
\newcommand{\fitLogSeedHaloRow}{$6.5^{+1.4}_{-1.0}$ & $6$}
\newcommand{\fitLogSeedMassRow}{$2.5^{+1.2}_{-0.9}$ & $2$}
\newcommand{\fitLogFoccRow}{$-1.3^{+0.9}_{-1.2}$ & $-1.5$}

\newcommand{\fitFthrSixtyEight}{$1.2$--$2.9$}

\newcommand{\fitFthrFid}{2.1}

\newcommand{\fitEpsC}{10^{-3.8}}
\newcommand{\fitEpsCFactorB}{sixty times}

\newcommand{\fitPBHNbodyHigh}{1.0}
\newcommand{\fitPBHNbodyLow}{0.5}
\newcommand{\fitPBH}{0.7}
\newcommand{\fitXiKeep}{$5\%$}
\newcommand{\fitEpsCConc}{10^{-3.8}}
\newcommand{\fitFBHc}{$1.0\%$}

\newcommand{\fitSeedConclusion}{the LRDs mildly prefer light seeds, below $10^{3}M_\odot$, but do not exclude heavy ones up to $10^{5}M_\odot$}
\newcommand{\fitEvoLightMseed}{2}
\newcommand{\fitEvoZplant}{25}
\newcommand{\fitEvoHeavyMseed}{10^{4}}

\newcommand{\fitEvoZmergA}{20.6}
\newcommand{\fitEvoZmergB}{7.8}
\newcommand{\fitEvoZsupply}{18.5}

\newcommand{\fitNlrdPeakZ}{5.5}
\newcommand{\fitNlrdEndZ}{2}
\newcommand{\fitAbTensionLin}{1.2}

\newcommand{\fitSedTurnover}{$3280$ ($3140$--$3470$)}
\newcommand{\fitSedDepth}{$1.67$ ($1.47$--$1.85$)}
\newcommand{\fitSedBetaOpt}{$0.73$ ($0.53$--$0.89$)}
\newcommand{\fitBimodCompactR}{0.02$--$0.07}

\newcommand{\fitBimodShareLow}{60\%}
\newcommand{\fitBimodShareHigh}{45\%}
\newcommand{\fitHaloRange}{$10^{10.4}$--$10^{10.9}M_\odot$}

\newcommand{\fitMstarPeak}{8.3}
\newcommand{\fitMstarMedian}{8.41}

\newcommand{\fitLRDMbhRange}{$10^{5.5}$--$10^{6.7}M_\odot$}

\newcommand{\fitHvLRDsingleTrue}{5.8}
\newcommand{\fitHvLRDsingleVir}{7.3}
\newcommand{\fitHvTenQSOone}{3.0}
\newcommand{\fitOptResBright}{0.8}
\newcommand{\fitOptResFaint}{0.4}

\newcommand{\fitMsLrdN}{29}

\newcommand{\fitMsLrdInTwo}{23}

\newcommand{\fitMsWithinThree}{five in six}

\newcommand{\papertitle}{Little Red Dots are merger-compacted galaxies with enveloped black holes}

\begin{document}

\title{\papertitle}

\author{Juan Urrutia}
\email{juan.urrutia@kbfi.ee}
\affiliation{Keemilise ja Bioloogilise F\"u\"usika Instituut, R\"avala pst. 10, 10143 Tallinn, Estonia}
\affiliation{Instituto de Física Teórica UAM/CSIC, 
C/ Nicolás Cabrera 13--15, Universidad Autónoma de Madrid}

\author{Malcolm Fairbairn}
\email{malcolm.fairbairn@kcl.ac.uk}
\affiliation{King's College London, Strand, London, WC2R 2LS, United Kingdom}

\author{Ville Vaskonen}
\email{ville.vaskonen@kbfi.ee}
\affiliation{Keemilise ja Bioloogilise F\"u\"usika Instituut, R\"avala pst. 10, 10143 Tallinn, Estonia}

\author{John Ellis}
\email{john.ellis@cern.ch}
\affiliation{King's College London, Strand, London, WC2R 2LS, United Kingdom}
\affiliation{Theoretical Physics Department, CERN, Geneva, Switzerland}

\begin{abstract}
The Little Red Dots (LRDs) discovered by JWST are about ten times smaller than galaxies of comparable stellar mass and redshift, and as we show, are too abundant to arise from the low-spin tail of the galaxy population.  We propose that LRDs occur when major mergers remove angular momentum from the gas, allowing it to fall into a compact core where it forms stars and feeds the central black hole. We present a semi-analytic population model where rapid accretion produces an optically thick envelope.  Our joint fit to LRD sizes, redshift-dependent abundance, and rest-frame optical and UV luminosity functions places the threshold for envelope formation at \(1.2\)–\(2.9\) times the Eddington accretion rate. The model reproduces the abundance peak at \(z\simeq5.5\) and predicts a V-shaped spectrum, with optical emission dominated by the compact envelope and more extended UV emission from stars. The predicted LRD black hole masses are \(10^{5.5}\)–\(10^{6.7}\,M_\odot\), which is significantly smaller than the mass estimated from the LRD broad lines, we therefore propose that electron scattering in the envelope is responsible for their width, not virial motion. The upper end of the predicted black hole mass distribution can account for quasars as well as most other broad-line AGNs once survey volumes are taken into account.
\\ \\
\noindent
KCL-PH-TH/2026-31, CERN-TH-2026-307
\end{abstract}

\maketitle
\section{Introduction}

One of the most intriguing discoveries of JWST has been the Little Red Dots (LRDs). They are very compact, with radii of $\mathcal{O}(100)\,{\rm pc}$, and appear red in the optical, and make up around $1$--$3\%$ of the high-$z$ galaxies~\cite{Labbe:2022ahb,Matthee:2023utn,Greene:2024phl,Kokorev:2024kqm}. Their abundance has a distinct evolution: it peaks between $z=8$ and $z=4$, with a tail at lower $z$~\cite{Kocevski:2025tft,Kokorev:2024kqm,Ma:2025qna}. Their spectra, $f_\lambda$, have a characteristic V-shape, with the minimum at $\sim3000$--$4000\,\text{\AA}$ and slopes $\beta \sim -2$ in the UV and $\beta \sim 0$ in the optical~\cite{Kocevski:2025tft,2025ApJ...995..118S}. They are X-ray weak~\cite{Sacchi:2025xjk} and show little or no variability~\cite{Kokubo:2024ukw,Zhang:2025wce,2026ApJ...996....6S}. They also show broad emission lines. From these, the masses of their central black holes (BHs) have been estimated using the virial calibrations of local AGN. The BHs appear overweight relative to the stellar masses of their hosts, with ratios of $1$--$10\%$, far above the local measurements~\cite{Greene:2024phl,2025arXiv251007376J}. Recent observations resolve an extended component around an unresolved centre, and the centre dominates the optical light. The extended component is seen in stacks of the rest-frame optical~\cite{2026NatAs.tmp..179Z} and, more extended, in the rest-frame UV~\cite{2026arXiv260324700C}.

The leading hypothesis for the LRDs is a phase in which the central BH accretes heavily, potentially above the Eddington rate. In this picture, the BH is surrounded by an envelope of gas at $\sim5000\,{\rm K}$, whose high column density of ionised gas shields the X-rays from the accretion disc, while star formation continues outside it~\cite{Inayoshi:2025lsf,Naidu:2025rpo,deGraaff:2025uvk,Kido:2025vhx,Begelman:2025upi,2026Natur.649..574R}. Although the envelope picture is becoming favoured~\cite{2026NatAs..10.1261I}, it describes only the exterior of an LRD, not its origin, which is still debated. An LRD could be a heavy seed just forming~\cite{Chon:2026vqc,Pacucci:2026ovn}, the first accretion episode of a seed~\cite{Inayoshi:2025isg}, a BH in a phase of high accretion~\cite{Lambrides:2024ugh}, a structure made of primordial BHs~\cite{Zhang:2025tgm}, or something else entirely. Other scenarios have the LRD follow the compaction of feedback-free star clusters~\cite{Dekel:2026pdi} or the growth of a seed in a nuclear star cluster~\cite{Kritos:2025aqo}. Refs.~\cite{Loeb:2024zpp,Pacucci:2025tyl} proposed that the LRDs are simply the low-spin tail of the regular galaxies. We show that they are too abundant to be that tail, so something has to remove the angular momentum of their gas.

In this paper, we develop a model of the high-$z$ galaxies with two phases. In the long phase, the galaxy is approximately in equilibrium with its interstellar medium, and its size follows from the angular momentum of its halo. A single spin distribution accounts for the sizes of the great majority of the galaxies observed by JWST. A short phase begins when the gas loses its angular momentum and is able to fall inwards~\cite{Dekel:2013foa,2015MNRAS.450.2327Z,2026arXiv260623683R}. This infalling gas triggers both a burst of star formation in the central region and BH accretion~\cite{Hopkins:2009td}. Following Refs.~\cite{Mihos:1995ri,Hopkins:2007hc}, we take the trigger to be a major merger which reduces the spin of the gas.

We build the model from a set of established ingredients: sizes set by the angular momentum of the dark matter halos~\cite{Mo:1997vb,Bullock:2000ry}, the compaction of the gas by mergers~\cite{Dekel:2013foa,2015MNRAS.450.2327Z,Lapiner:2023udw}, a galaxy model based on the equilibrium with the accretion of the halo, the so-called bathtub models~\cite{Bouche:2009gm,Dave:2011ak,Lilly:2013vsa}, the quasi-static opaque envelope which radiates at or close to the Eddington luminosity~\cite{Begelman:2007je,Kido:2025vhx,Begelman:2025upi} with the spectrum of a black body close to the Hayashi temperature~\cite{Inayoshi:2025lsf,Naidu:2025rpo,deGraaff:2025uvk}. We assume that the lines are broadened not by the mass of the central object but by electron scattering~\cite{2026Natur.649..574R,Sneppen:2026zjf}. We then test this semi-analytic population model against the data.

Population models of the LRDs and of the overmassive BHs already exist, among them those of Refs.~\cite{Inayoshi:2025isg,Dekel:2026pdi} mentioned above. A semi-analytic model has short super-Eddington bursts triggered by major mergers~\cite{Trinca:2024dgt}, but does not use them to fit the LRD properties. Others follow nuclear bursts of star formation on merger trees~\cite{Chen:2026lal}, or the demography of the LRDs read as BHs inside envelopes~\cite{Umeda:2025bha}. Seed BHs and nuclear starbursts have been evolved together inside an envelope~\cite{Inayoshi:2025cfk}, and light and heavy seeds have been shown to converge to overmassive BHs~\cite{2025ApJ...983L..37H}. Semi-analytic models and cosmological simulations have been used to select LRDs in synthetic surveys~\cite{2026MNRAS.547ag478H,2026OJAp....973389L}, and the luminosity functions of the LRDs have been modelled as those of obscured broad-line AGN seen at high inclination~\cite{Madau:2026ldo}. 

In our model we consider an LRD to be a regular galaxy that meets the following conditions:
\begin{enumerate}
\item{First, the gas compacted by the merger feeds the BH. When the BH is fed above a threshold Eddington ratio, which we fit, we assume that it is enveloped;}
\item{Secondly, the envelope outshines the stars, so that the galaxy is red;} 
\item{Thirdly, the galaxy is bright enough to be detectable by current surveys.}
\end{enumerate}
We then fit this semi-analytic population model to the data on the LRDs. Unlike the population models above, ours is fitted jointly to the sizes, the abundance and the optical and UV luminosity functions of the LRDs, and predicts their other properties.

The fit has three important physical consequences. First, a fraction $\simeq\fitPBH{}$ of the major mergers must strip the gas of nearly all its angular momentum. Secondly, the envelope must form close to the Eddington rate: the fit places the threshold at \fitFthrSixtyEight{} times the Eddington rate. Thirdly, the compacted gas must form stars slowly and feed the BH generously. Otherwise, the burst would outshine the envelope, the LRDs would be blue, and their UV luminosity function would be too bright. 

The model also makes predictions beyond the fit. It predicts a second kind of LRD, extended in the rest-frame UV, nearly as common as the compact one. It places the LRDs in halos whose clustering is consistent with that measured, with host stellar masses consistent with population studies. As for the BHs, most of the population has masses below those measured by JWST. We explain this with two different mechanisms. The heaviest BHs per stellar mass among the regular broad-line AGN can be explained, like the quasars, as the heaviest BHs in the volume of the survey~\cite{2025ApJ...981...19L}. The LRDs are far more common, so they cannot be the tail of the distribution; their masses can be explained by electron scattering in the front of the envelope~\cite{2026Natur.649..574R}. The model cannot explain the most extreme ratios of BH to stellar mass, such as that of QSO1, which suggests that these objects may be a different population from the majority of the LRDs. This is also suggested by the stellar mass of QSO1, which does not follow the rest of the LRD population. 

Here we summarise the main results of the paper:-
\begin{itemize}
\item {We show that Little Red Dots (LRDs) are too compact and too numerous to be explained by the low-spin tail of ordinary galaxies. We propose that major mergers remove angular momentum from the gas, driving it into a compact core that feeds the central black hole.}
\item{A joint fit to LRD sizes, abundances and optical and UV luminosity functions places the threshold for envelope formation at \(1.2\)–\(2.9\) times the Eddington accretion rate.}
\item{The model reproduces the abundance peak at \(z\simeq5.5\) and predicts a V-shaped spectrum, with the envelope dominating the optical light and stars producing a more extended UV component.}
\item{The model predicts typical LRD black hole masses of \(10^{5.5}\)–\(10^{6.7}\,M_\odot\). Electron scattering in the envelope therefore explains their broad lines and the resulting overestimates of virial mass.}
\item{The most massive black holes in the model can explain the observed quasars and most other broad-line AGN once survey volume is taken into account. The dynamical mass of QSO1 remains unexplained.}
\end{itemize}

The paper is organised as follows. Section~\ref{sec:sizes} shows that the sizes of the regular galaxies follow from their spin, and that the LRD population is not compatible with being their low-spin tail. Section~\ref{sec:dynamics} follows a galaxy through the model: the smooth mode, the compaction, the burst and the seeds. Section~\ref{sec:envelope} describes the envelope, Section~\ref{sec:pop} counts the LRDs and Section~\ref{sec:fit} fits the data. Section~\ref{sec:spectrum} gives the spectrum and Section~\ref{sec:pred} the predictions. We conclude in Section~\ref{sec:conc}.

\section{Galaxy sizes and LRDs}
\label{sec:sizes}

We assume that the radial size of a galaxy is set mainly by its angular momentum, which is the main obstacle to gravitational collapse. The angular momentum of the host halo is measured by the dimensionless spin parameter $\lambda$~\cite{Mo:1997vb,Bullock:2000ry}.  If the baryons relax into a rotationally supported disc, the characteristic radius of the galaxy is
\bea \label{eq:rspin}
    R_\lambda(M,z) &= \frac{\lambda\,R_{\rm v}(M,z)}{\sqrt{2}}\,,\\
    R_{\rm v}(M,z) &= \left[\frac{3 M}{4\pi\,\Delta_{\rm v}\,\rho_c(z)}\right]^{1/3} \,,
\eea
where $M$ is the virial mass of the halo, $R_{\rm v}$ its virial radius at the overdensity $\Delta_{\rm v}=200$, and $\rho_c(z)$ the critical density. The spin varies from halo to halo. We take its distribution for regular galaxies to be lognormal, with median $\bar\lambda$ and width $\sigma_{\ln\lambda}$,
\be \label{eq:spinscatter}
    \frac{{\rm d}P}{{\rm d}\ln\lambda} = \frac{1}{\sqrt{2\pi}\,\sigma_{\ln\lambda}} \exp\!\left[-\frac{\ln^2(\lambda/\bar\lambda)}{2\sigma^2_{\ln\lambda}}\right] \,,
\ee
which is a good fit to the spins of halos in $N$-body simulations~\cite{Bullock:2000ry}. To compare with the observed sizes, we need the stellar mass $M_*$ of the galaxy that a halo of mass $M$ holds. We obtain it from the star formation rate
\be \label{eq:dotMstar}
    \dot M_{*} = f_{*}(M,z)f_B\dot M \,,
\ee
where $\dot M$ is the growth rate of the halo, $f_B\approx 0.16$~\cite{Planck:2018vyg} is the cosmic baryon fraction and $f_*(M,z)$ is the star formation efficiency. Ref.~\cite{Urrutia:2025fvp} fitted $f_*$ to the UV luminosity function at $z=4$--$25$. Appendix~\ref{app:eps} gives its form and two corrections between the mass in stars formed and the stellar masses that are observed.

We fit the median and the width of the spin distribution, Eq.~\eqref{eq:spinscatter}, to the sizes of the high-$z$ galaxies observed with JWST. Ref.~\cite{2025A&A...698A..30A} reports the relation between their semi-major axes, stellar masses and redshifts:
\bea
    \log_{10} \frac{a}{\rm kpc} &= 0.215 \log_{10} \frac{M_*}{5\times10^{10} M_\odot} \\
    &\qquad - 0.807 \log_{10} (1+z) + 0.947 \,.
\eea
The relation is based on about 3500 galaxies at $3\le z < 9$, with stellar masses in the range $8\le \log_{10}(M_*/M_\odot)\le 11$. To compare it with $R_\lambda$, we use the circularised radius $R_{\rm eff}=a\sqrt{b/a}$, with the typical axis ratio $b/a\simeq0.56$ of star-forming galaxies~\cite{2014ApJ...792L...6V}. We fit the median $\bar\lambda$ to this relation and the width $\sigma_{\ln\lambda}$ to its intrinsic scatter, $\simeq0.20\,$dex in size at fixed stellar mass~\cite{2025A&A...698A..30A}.\footnote{We attribute the observed scatter entirely to the spin. This overestimates the spread of the spins, since other sources of scatter contribute (e.g., the halo masses at fixed stellar mass, or the shapes of the galaxies).} We obtain
\be \label{eq:lambda_fit}
    \bar\lambda = 0.0403\pm0.0034 \,, \qquad
    \sigma_{\ln\lambda} = 0.461^{+0.070}_{-0.054} \,.
\ee
For reference, $N$-body simulations find $\bar\lambda \simeq 0.035$ and $\sigma_{\ln\lambda} \simeq 0.5$~\cite{Bullock:2000ry}. 

\begin{figure}
    \centering
    \includegraphics[width=\columnwidth]{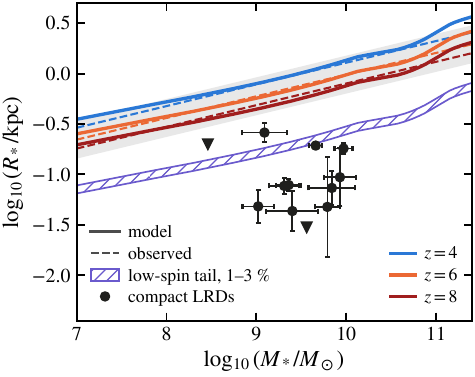}
    \caption{Sizes of regular galaxies and of a compilation of LRDs as a function of stellar mass. We show with dashed lines the observed relation of Ref.~\cite{2025A&A...698A..30A} at $z=4,6,8$ and with full lines the prediction of our model. Hatched band: the bound of Eq.~\eqref{eq:tail_offset} on the most compact $1$--$3\%$ of the regular galaxies at $z=7$. Black points: the compact $12$ LRD sizes in the rest-frame UV. We can see how the LRDs are too abundant to be this small.}
    \label{fig:fits}
\end{figure}

Fig.~\ref{fig:fits} compares the model with observations of regular galaxies in the $(M_*, R_*)$ plane at $z=4$, $6$ and $8$. With only two parameters, the model reproduces well how the sizes depend on both redshift and stellar mass. This is a non-trivial success, because the link between the stellar mass and the halo, which provides the spin, is not fitted here. It comes from integrating the star formation rate fitted to the UV luminosity function~\cite{Urrutia:2025fvp}, with the same conversion factor $\kappa_{\rm UV}$ that we use in Section~\ref{sec:pop}.

We can see in Fig.~\ref{fig:fits} that the UV-resolved LRDs, the black points, which are compiled from Refs.~\cite{Labbe:2022ahb,2023ApJ...955L..12B,Baggen:2024vef,2024ApJ...969L..13W,2023ApJ...956...61A,Akins:2025add,Ma:2024jkd},~\footnote{We keep the $12$ LRDs at $z=6.5-8.8$ whose size is measured in the rest-frame UV, in the JWST/NIRCam bands F115W~\cite{Ma:2024jkd} and F200W~\cite{2023ApJ...955L..12B,Baggen:2024vef}. We take their stellar masses for a Chabrier IMF and, where they are available, from fits that include the nucleus. We circularise the major-axis radii of Refs.~\cite{2023ApJ...955L..12B,Baggen:2024vef} with their measured axis ratios.} are much smaller than the regular galaxies. The stellar masses are a significant source of uncertainty. In order to measure how compact the LRDs are, we compare each of them with the median regular galaxy of the same stellar mass. We define $x \equiv \log_{10} R_{\rm eff}/R_{\bar\lambda}$, where $R_{\bar\lambda}$ is the radius of Eq.~\eqref{eq:rspin} at the median spin. Fitting a lognormal of the form of Eq.~\eqref{eq:spinscatter} to the LRD sizes at fixed stellar mass, we obtain
\be \label{eq:xi_calib}
    \langle x\rangle_{\rm LRD} = -0.86^{+0.11}_{-0.12}\,,\qquad
    \sigma_{x,{\rm LRD}} = 0.34^{+0.11}_{-0.08}\,,
\ee
with $\sigma_{x,{\rm LRD}}$ the width of the LRD distribution in $x$.

Refs.~\cite{Loeb:2024zpp,Pacucci:2025tyl} proposed that the LRDs are simply the low-spin tail of the distribution~\eqref{eq:spinscatter}. This would account for their compactness, their abundance and its evolution. If so, the LRDs are a subset of the regular galaxies, picked out by some selection that favours small sizes. Their distribution in $x$ would then be
\be
    p_{\rm LRD}(x) \propto w(x)\,p(x)\,,\qquad 0\le w(x)\le 1\,,
\ee
where $p(x)$ is a Gaussian of zero mean and width $\sigma_x=\sigma_{\ln\lambda}/\ln10=0.20$\,dex and $w(x)$ is the probability that a galaxy of size $x$ is selected as an LRD, whatever the selection is.  Two numbers test this hypothesis: the offset $\langle x\rangle=-0.86$ of Eq.~\eqref{eq:xi_calib}, and the fraction of the galaxies that are LRDs, $f_{\rm LRD}\simeq1-3\%$~\cite{Matthee:2023utn,Greene:2024phl,Kokorev:2024kqm}. Of all the selections that keep a fraction $f_{\rm LRD}$ of the regular galaxies, the most compact is a sharp cut that keeps the smallest ones. Any other selection of the same size keeps some larger galaxies, and so has a smaller mean offset. The mean offset of the sharp cut is that of the tail of a Gaussian, so every selection obeys
\be \label{eq:tail_offset}
    |\langle x\rangle| \le \sigma_x \, \frac{\varphi(z_f)}{f_{\rm LRD}} \,,
    \qquad z_f\equiv\Phi^{-1}(f_{\rm LRD})\,,
\ee
with $\varphi$ the standard normal density, $\Phi$ its cumulative distribution and $z_f$ the quantile of the cut in units of $\sigma_x$.

The most compact $1$--$3\%$ of the regular galaxies can thus be at most a factor of three smaller than the median, the hatched band in Fig.~\ref{fig:fits}. However, the LRDs are a factor of seven smaller. The argument can also be turned around. To produce the observed offset, the spin distribution would have to be almost twice as wide as the fit~\eqref{eq:lambda_fit}, four to six standard deviations away from it. We conclude that the LRDs seem to be too abundant to be the low-spin tail of the regular galaxies, and that some mechanism has removed the angular momentum of their gas. Section~\ref{sec:dynamics} proposes such a mechanism.

\section{Galaxy dynamics}
\label{sec:dynamics}

\begin{figure*}
    \centering
    \thickmuskip=5mu
\medmuskip=4mu
\begin{tikzpicture}[scale=1.1,
  font=\small, >={Stealth[length=2.2mm,width=2.0mm]},
  gasout/.style={draw=blue!45!black, densely dashed, line width=0.85pt, fill=blue!5},
  gasin/.style ={draw=blue!55!black, line width=1.0pt, fill=blue!22},
  dust/.style  ={draw=brown!65!black, densely dotted, line width=1.0pt, fill=brown!7},
  photo/.style ={draw=orange!75!black, line width=1.0pt, fill=orange!38},
  flow/.style  ={->, line width=1.0pt, draw=blue!60!black},
  rad/.style   ={->, line width=0.85pt, draw=red!65!black, decorate,
                 decoration={snake, amplitude=0.28mm, segment length=1.35mm,
                             post length=1.2mm}},
  wind/.style  ={->, line width=1.0pt, draw=black!60},
  ndisc/.style ={draw=blue!55!black, line width=0.6pt, fill=blue!22},
  zoom/.style  ={draw=black!30, line width=0.6pt},
  lbl/.style   ={align=center, inner sep=0.5mm},
  tag/.style   ={lbl, fill=white, inner sep=0.5mm},
  head/.style  ={lbl, font=\small\bfseries},
]
\def\Rg{1.95}\def\rs{0.68}\def\Rd{2.05}\def\rp{0.98}
\coordinate (G) at (0,0);
\coordinate (N) at (7.6,0);

\node[tag, text=black!50] (nuc) at ($(G)!0.52!(N)$) {the nucleus,\\ enlarged};
\draw[->, line width=0.85pt, draw=black!45] ($(nuc.south)+(-0.80,-0.16)$) -- ($(nuc.south)+(0.80,-0.16)$);

\draw[gasout] (G) circle (\Rg);
\foreach \a in {20,65,110,155,200,245,290,335}
  \draw[flow] ($(G)+(\a:\Rg-0.10)$) -- ($(G)+(\a:\rs+0.16)$);
\draw[gasin] (G) circle (\rs);
\fill[black] (G) circle (0.075);
\node[tag, anchor=south east] at ($(G)+(138:\Rg+0.20)$) {$R_{\lambda}$};
\node[tag, anchor=north east] at ($(G)+(224:\rs+0.30)$) {$r_{\rm g}$};
\foreach \x/\y in {0.30/0.20,-0.24/0.32,-0.40/-0.10,0.12/-0.40,0.44/-0.18,-0.08/0.50,0.40/0.38,-0.47/0.22,-0.22/-0.38,0.20/0.02}
  \fill[yellow!85!orange, draw=orange!70!black, line width=0.45pt] ($(G)+(\x,\y)$) circle (0.048);
\node[lbl, anchor=west, text=black!75] (burst) at ($(G)+(2.08,-1.66)$) {burst of\\ star formation};
\draw[->, line width=0.85pt, draw=black!60] (burst.west) -- ($(G)+(0.20,-0.36)$);

\draw[dust] (N) circle (\Rd);
\draw[ndisc] ($(N)+(\rp-0.02,-0.045)$) rectangle ($(N)+(\Rd+0.12,0.045)$);
\draw[ndisc] ($(N)+(-\rp+0.02,-0.045)$) rectangle ($(N)+(-\Rd-0.30,0.045)$);
\draw[flow] ($(N)+(\Rd-0.05,0.19)$) -- ($(N)+(\rp+0.14,0.19)$);
\draw[flow] ($(N)+(-\Rd+0.05,0.19)$) -- ($(N)+(-\rp-0.14,0.19)$);
\foreach \a in {25,155,205,335}
  \draw[rad] ($(N)+(\a:\rp+0.06)$) -- ($(N)+(\a:\Rd+0.30)$);
\draw[photo] (N) -- ++(77:\rp) arc[start angle=77, end angle=-77, radius=\rp] -- cycle;
\draw[photo] (N) -- ++(103:\rp) arc[start angle=103, end angle=257, radius=\rp] -- cycle;

\fill[black!25, draw=black!60, line width=0.6pt] (N) ellipse (0.34 and 0.095);
\fill[black] (N) circle (0.062);
\foreach \s in {1,-1}{
  \draw[wind] ($(N)+(0,{0.13*\s})$) -- ($(N)+(0,{(\rp+0.45)*\s})$);}

\node[lbl, anchor=south west, text=red!65!black] at ($(N)+(0.36,\Rd+0.10)$)
  {red continuum};
\node[lbl, anchor=west] at ($(N)+(\Rd+0.20,1.50)$) {wind and $X$-rays\\ only along the funnels};
\draw[zoom, draw=black!55] ($(N)+(\Rd+0.17,1.50)$) -- ($(N)+(0.07,\rp+0.25)$);
\node[lbl, anchor=west] at ($(N)+(\Rd+0.20,0.58)$) {super-Eddington\\ disc};
\draw[zoom, draw=black!55] ($(N)+(\Rd+0.17,0.58)$) -- ($(N)+(0.34,0.04)$);
\node[lbl, anchor=west, text=blue!55!black] at ($(N)+(\Rd+0.20,-0.40)$) {nuclear disc:\\ gas with spin};
\draw[zoom, draw=blue!55!black] ($(N)+(\Rd+0.17,-0.40)$) -- ($(N)+(\Rd-0.25,-0.06)$);
\node[lbl, anchor=west, text=brown!65!black] at ($(N)+(\Rd+0.20,-1.40)$) {dust\\ sublimation};
\draw[zoom, draw=brown!65!black] ($(N)+(\Rd+0.17,-1.40)$) -- ($(N)+(-40:\Rd)$);
\node[lbl, anchor=south east] at ($(N)+(127:\rp+0.06)$) {$R_{\rm ph}$\\ $\tau\simeq1$};

\def\xa{-1.85}\def\dx{1.27}
\def\X#1{\xa+\dx*(#1+6)}
\draw[line width=0.85pt] ({\xa},-3.40) -- ({\X{3}},-3.40);
\foreach \e in {-6,...,3}{
  \draw[line width=0.85pt] ({\X{\e}},-3.40) -- ({\X{\e}},-3.28);}
\foreach \e in {-6,-4,-2,0,2}{
  \node[lbl, below, font=\footnotesize] at ({\X{\e}},-3.42) {$10^{\e}$};}
\node[lbl, below, font=\footnotesize] at ({\X{3.34}},-3.42) {pc};

\fill[orange!38, draw=orange!75!black, line width=0.7pt]
      ({\X{-1.7}},-3.22) rectangle ({\X{-1.0}},-3.02);
\fill[blue!22, draw=blue!55!black, line width=0.7pt]
      ({\X{1.40}},-3.22) rectangle ({\X{1.90}},-3.02);
\fill[blue!5, draw=blue!45!black, densely dashed, line width=0.7pt]
      ({\X{2.48}},-3.22) rectangle ({\X{3}},-3.02);

\fill[blue!12, draw=blue!55!black, line width=0.7pt]
      ({\X{0.06}},-3.22) rectangle ({\X{0.9}},-3.02);
\node[lbl, above, font=\footnotesize, text=blue!55!black] at ({\X{1.12}},-2.60) {nuclear disc};
\draw[zoom, draw=blue!55!black] ({\X{1.0}},-2.62) -- ({\X{0.55}},-3.02);
\node[lbl, above, font=\footnotesize] at ({\X{-5}},-2.98) {disc,\\ $\sim\!10\,r_{\rm Sch}$};
\draw[zoom, draw=black!55] ({\X{-5}},-3.00) -- ({\X{-5}},-3.28);
\node[lbl, above, font=\footnotesize, text=orange!72!black] at ({\X{-1.35}},-2.98)
  {$R_{\rm ph}$: $\tau\simeq1$,\\ $T_{\rm eff}\simeq5000\,$K};
\node[lbl, above, font=\footnotesize, text=brown!65!black] at ({\X{0}},-2.60) {sublimation};
\draw[zoom, draw=brown!65!black] ({\X{0}},-2.62) -- ({\X{0}},-3.28);
\node[lbl, above, font=\footnotesize, text=blue!55!black] at ({\X{1.65}},-2.98) {$r_{\rm g}$};
\node[lbl, above, font=\footnotesize] at ({\X{2.25}},-2.56) {stars};
\draw[zoom, draw=black!55] ({\X{2.15}},-2.58) -- ({\X{2}},-3.28);
\node[lbl, above, font=\footnotesize, text=blue!45!black] at ({\X{2.74}},-2.98) {$R_{\lambda}$};

\end{tikzpicture}
    \caption{Schematic of an LRD. \emph{Left}: the merger compacts the gas from $R_{\lambda}$ to $R_{\rm c}=\xi^2R_{\lambda}$, where it forms stars in a burst; the old stars stay at $R_\lambda$. \emph{Right}: the nuclear disc thickened into the envelope, with its polar funnels and its photosphere. \emph{Bottom}: the radii on a logarithmic scale; $r_{\rm Sch}$ is the Schwarzschild radius, and the nuclear disc is where the gas that feeds the BH circularises.}
    \label{fig:envelope}
\end{figure*}
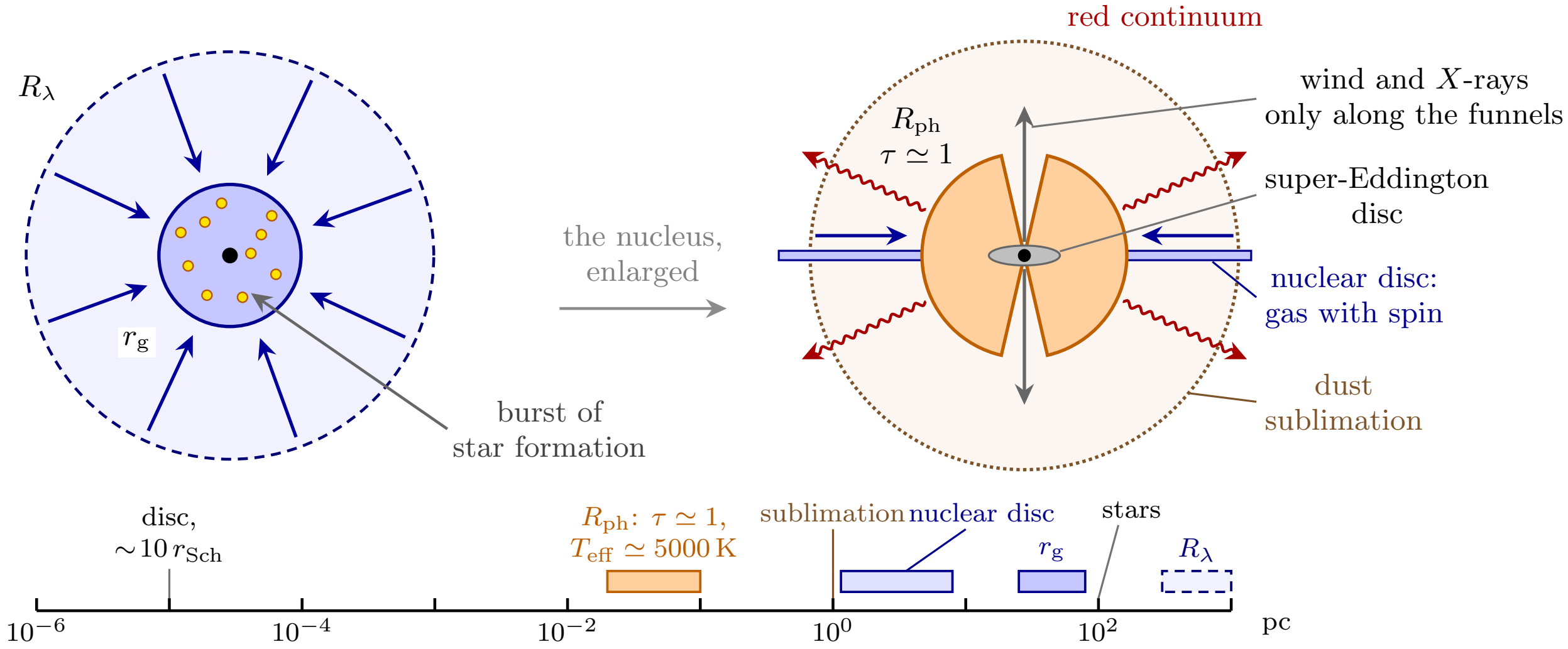

Between mergers, the galaxy grows in equilibrium with the environment of the halo. Its halo accretes gas, which forms stars in a disc of radius $R_\lambda$. The SNe and the wind of the BH expel part of this gas, and the BH accretes a share of what remains. A major merger changes this by stripping the angular momentum of the gas, but not the stars. The gas is compacted towards the centre, where it forms additional stars and feeds the nucleus. We assume that, above a threshold, the infall to the BH saturates and an envelope wraps the BH. While the envelope outshines the stars and is bright enough to be included in the survey, the galaxy is an LRD. It appears as a red point source in the optical, surrounded by the young stars of the burst. When the feeding falls below the threshold, the envelope disperses, and the wind of the BH blows out the rest of the compacted gas. As the burst fades and fresh gas forms new stars in the disc, the galaxy returns to a size typical of the regular galaxies. The left panel of Fig.~\ref{fig:envelope} illustrates this sequence.

\subsection{The smooth mode between mergers}
\label{sec:smooth}

Between mergers, the disc is stable, and the baryons arrive in the halo at the usual cosmic rate $f_B\dot M$. The disc turns the gas that it accumulates into stars, passes it to the BH, or loses it due to the winds of the SNe and of the BH, which return it to the halo. We call this regime, and the growth of the BH in it, the smooth mode. The cold gas mass $M_{\rm g}$ in the disc obeys the continuity equation
\be \label{eq:continuity}
    \dot M_{\rm g} = \dot M_{\rm in} - \dot M_* - \dot M_{\rm ej} - \dot M_{\rm BH} \,,
\ee
where $\dot M_{\rm in}$ is the rate at which the disc draws gas from the halo, which cannot exceed the rate $f_B\dot M$ at which the baryons arrive, $\dot M_*$ is the star formation rate of Eq.~\eqref{eq:dotMstar}, $\dot M_{\rm ej}$ is the rate at which the SNe and the BH expel gas, and $\dot M_{\rm BH}$ is the accretion rate of the BH.

We estimate the gas mass of the disc, $M_g$, from its star formation rate, assuming that the gas turns into stars with a fixed efficiency $\epsilon_*$ per free-fall time. The star formation rate is that of Eq.~\eqref{eq:dotMstar}. Locally, the same rate is set by the gas mass and its free-fall time~\cite{Krumholz:2006jb,Krumholz:2011jm,Bouche:2009gm,Dave:2011ak,Lilly:2013vsa,Dekel:2014nua},
\be \label{eq:mgas}
    \dot M_* = \frac{\epsilon_* M_{\rm g}}{t_{\rm ff}(R_\lambda)} \,, \qquad
    t_{\rm ff}(R_\lambda) = \sqrt{\frac{3\pi}{32G\bar\rho(R_\lambda)}} \,,
\ee
where $\bar\rho(R_\lambda)$ is the mean total mass density inside $R_\lambda$. Equating the two rates gives the gas mass $M_{\rm g}$. We take $\epsilon_*=10^{-2}$, the value measured in regular galaxies~\cite{Krumholz:2006jb,Krumholz:2011jm}.

We consider the kinetic feedback on the gas from both the SNe~\cite{Dekel:1986ehj,Murray:2004dd,Hopkins:2011rj,2015MNRAS.454.2691M} and the accreting BH~\cite{Silk:1997xw,King:2003ix,DiMatteo:2005ttp,King:2015caa}. The mass ejection rate follows from energy conservation,
\bea \label{eq:ej_energy}
    \dot M_{\rm ej} &= \frac{2 (\dot E_{\rm SN}+\dot E_{\rm AGN})}{v^2_{\rm esc}(R_\lambda)}\\
    &=\frac{2 (\Lambda_{\rm SN}\dot M_*+\Lambda_{\rm AGN}\dot M_{\rm BH})}{v^2_{\rm esc}(R_\lambda)}\\
    &\equiv \lambda^*_{\rm ej}\,\dot M_*+\lambda^{\rm BH}_{\rm ej}\,\dot M_{\rm BH}\,.
\eea
Here $v_{\rm esc}(R_\lambda)$ is the escape velocity at $R_\lambda$, $\Lambda_{\rm SN}$ is the energy deposited per unit stellar mass formed, and $\Lambda_{\rm AGN}$ that per unit mass accreted. The factors $\lambda^*_{\rm ej}$ and $\lambda^{\rm BH}_{\rm ej}$ give the mass ejected per unit mass formed into stars and per unit mass accreted. For the SNe, $\Lambda_{\rm SN} \equiv \epsilon_{\rm w,SN}\,v_{\rm SN}^2$ with $v_{\rm SN}^2 = E_{\rm SN}/m_{\rm SN}$. Each explosion releases $E_{\rm SN}=10^{51}\,$erg, and a Salpeter IMF gives one SN per $m_{\rm SN}=134\,M_\odot$ of stars formed~\cite{Dayal:2014cda}. We assume that a fraction $\epsilon_{\rm w,SN}=0.3$ of that energy goes into the wind. For the BH, $\Lambda_{\rm AGN}\equiv\epsilon_{\rm w}c^2$, where $\epsilon_{\rm w}$ is the coupling of its feedback. The coupling depends on how the accretion rate compares with the Eddington rate,
\bea \label{eq:t_Edd}
    \dot M_{\rm Edd} &= \frac{M_{\rm BH}}{t_{\rm Edd}} \,,\\
    t_{\rm Edd} &= \frac{\epsilon_{\rm r}\sigma_{\rm T}c}{4\pi G m_{\rm p}} \simeq 45\,{\rm Myr}\left(\frac{\epsilon_{\rm r}}{0.1}\right) ,
\eea
where $\sigma_{\rm T}$ is the Thomson cross section, $m_{\rm p}$ the proton mass and $\epsilon_{\rm r}$ the radiative efficiency. We take $\epsilon_{\rm r}=0.1$, which corresponds to a BH of moderate spin~\cite{Bardeen:1972fi,Novikov:1973kta}. Below the Eddington rate we take the coupling calibrated on the local relations between BHs and their hosts, $5\%$ of the radiated energy~\cite{DiMatteo:2005ttp}, which gives $\epsilon_{\rm w}=5\times10^{-3}$. Above the Eddington rate the accretion disc is thick, and its jets and winds carry an energy comparable to the accreted rest mass~\cite{Husko:2024doa}, so there we take $\epsilon_{\rm w}=1$.

The continuity equation limits the gas supply to the BH. In equilibrium, the reservoir is approximately steady, with $\dot M_{\rm g} \simeq 0$. The luminosity function fixes the star formation, and the stars and their winds use a fraction $f_*(1+\lambda^*_{\rm ej})$ of the gas that arrives in the halo. The BH and its wind can take at most the rest. For each unit of mass that the BH accretes, its wind unbinds $\lambda^{\rm BH}_{\rm ej}$ from the disc, and the disc must replace both. The largest rate at which the smooth mode can feed the BH is reached when the disc draws in all the gas that arrives, $\dot M_{\rm in} = f_{\rm B} \dot M$, which gives
\be \label{eq:nucleus}
    \dot M_{\rm BH,max}  = f_{\rm B}\dot{M}\,\frac{\max\left[0, \, 1-f_{*}(1+\lambda^{*}_{\rm ej})\right]}{1+\lambda^{\rm BH}_{\rm ej}} \,.
\ee
For our SN coupling this rate vanishes only in the shallow halos of the highest redshifts, where the star formation is efficient and the SNe eject more gas than arrives. Simulations also find that SN feedback starves the BHs in shallow potential wells~\cite{2015MNRAS.452.1502D,2017MNRAS.468.3935H,Mehta:2026ojg}. At lower redshift, the stars and their SNe use at most about half of the gas that arrives, and the rest is left to the BH and its wind. 

The rate of Eq.~\eqref{eq:nucleus} depends on the coupling $\epsilon_{\rm w}$ through $\lambda^{\rm BH}_{\rm ej}$, and outside an envelope the coupling switches at the Eddington rate. The feedback-limited accretion rate of the BH is then
\be\label{eq:BH_smooth}
    \dot M_{\rm BH,fb} = 
    \begin{cases} 
        \dot M_{\rm weak}\,, & \dot M_{\rm weak} \le \dot M_{\rm Edd}\,,\\
        \dot M_{\rm Edd}\,, & \dot M_{\rm strong} \le \dot M_{\rm Edd} < \dot M_{\rm weak}\,,\\ 
        \dot M_{\rm strong}\,, & \dot M_{\rm Edd} < \dot M_{\rm strong}\,,
    \end{cases}
\ee
where $\dot M_{\rm weak} \equiv \dot M_{\rm BH,max}\big(\epsilon_{\rm w} = 5\times10^{-3}\big)$ and $\dot M_{\rm strong} \equiv \dot M_{\rm BH,max}\big(\epsilon_{\rm w} = 1\big)$. In addition, the accretion cannot exceed the Bondi rate~\cite{Bondi:1952ni} at which the gravity of the BH captures gas from the disc,
\be\label{eq:bondi}
    \dot M_{\rm B} = \frac{4\pi G^2M_{\rm BH}^2\rho_{\rm g}}{c_{\rm s}^3}\,,\qquad \rho_{\rm g}=\frac{3M_{\rm g}}{4\pi R_\lambda^3}\,,
\ee
with the sound speed $c_{\rm s}=10\,{\rm km\,s^{-1}}$. The accretion rate of the BH in the smooth mode is thus 
\be
    \dot M_{\rm BH,s} = \min(\dot M_{\rm BH,fb},\dot M_{\rm B}) \,.
\ee
Since $\dot M_{\rm B}\propto M_{\rm BH}^2$, the bound matters only for the light BHs, where the effect effectively prevents light seeds from growing.

\subsection{The compaction by a merger}
\label{sec:compaction}

To explain the very compact nature of the LRDs, we propose that they are galaxies whose gas has lost a large fraction of its angular momentum. Galaxy mergers provide a natural trigger, and close pairs of compact sources are common among the LRDs~\cite{2026arXiv260527903B}.~\footnote{We note, however, that other triggers are possible, such as bar instabilities.} Qualitatively, the mechanism is as follows. As the companion approaches, its tide excites a bar in each disc, and the bar torques the gas~\cite{Barnes:1996qt,Hopkins:2008gb}. When the galaxies coalesce, these torques and the shocks between the gas discs remove most of the angular momentum of the gas~\cite{Mihos:1995ri,Hopkins:2007hc,Capelo:2016vif,Lapiner:2023udw}. The gas then sinks towards the centre and transfers its angular momentum to the stars and the dark matter. Being collisionless, these cannot dissipate, and they remain extended~\cite{Mihos:1994ka,Hopkins:2008pe}. The BH of the companion, carried in by its own compact nucleus~\cite{Mayer:2007vk,VanWassenhove:2013ota}, also sinks inside the compact body. We do not follow the merger of the two BHs. We also do not add the BH of the companion to that of the host, which grows only by the gas that the burst brings to the nucleus.

Simulations of gas-rich major mergers bring a large fraction of the gas within the central few hundred parsecs~\cite{Hopkins:2008gb,Capelo:2014gqa,Capelo:2016vif}. We model this compaction as an instantaneous loss of the angular momentum of the gas at the coalescence, $\lambda \to \xi^2 \lambda$ with $\xi < 1$, so that the gas contracts to the radius $R_{\rm c} = \xi^{2}R_\lambda$. We fit $\xi^2$ in Section~\ref{sec:fit}.

We take both components, the compacted gas and the old stars in the disc, to have Plummer profiles. For a Plummer profile the projected half-light radius equals the scale radius. Let a fraction $f_{\rm c}$ of the light come from the compact core, of radius $\xi^2R_\lambda$, and the rest from the extended component, of radius $R_\lambda$. The half-light condition then gives the half-light radius $R_*$ of the whole object (see Appendix~\ref{app:halflight}),
\be \label{eq:twocomp}
    R_*^2 = \left(\!\sqrt{b^2+\xi^4}-b\right) R_\lambda^2 \,, \quad b \equiv \left(f_{\rm c}-\tfrac12\right)\!\left(1-\xi^4\right),
\ee
which interpolates between $R_* = R_\lambda$ for $f_{\rm c} = 0$ and $R_* = \xi^2 R_\lambda$ for $f_{\rm c} = 1$. After the merger, the galaxy regains its size by forming stars outside the compact region, from fresh gas accreted from the circumgalactic medium~\cite{Mo:1997vb,Bullock:2000ry}. This new gas arrives without the torques of the merger and settles into the disc. Simulations find that cold streams bring in at least the specific angular momentum of the halo~\cite{Stewart:2013at,Danovich:2014zpa}. In this sense, the two reservoirs never mix, since only the gas can lose angular momentum. After the event, the share of the light in the core changes as the three stellar populations evolve,
\be \label{eq:fc}
    f_{\rm c}(t) = \frac{L_{\rm c}(t)}{L_{\rm c}(t) + L_{\rm old}(t) + L_{\rm ext}(t)}\,,
\ee
where $L_{\rm c}$, $L_{\rm old}$ and $L_{\rm ext}$ are the luminosities of the stars formed in the burst, of the pre-existing stars and of the re-forming disc. Appendix~\ref{app:halflight} gives their time dependences.

\subsection{The burst after a compaction}
\label{sec:burst}

At the coalescence of the galaxies, at time $t_{\rm c}$, the free gas of mass $M_{\rm g,0}\equiv M_{\rm g}(t_{\rm c})$ of Eq.~\eqref{eq:mgas} is compacted to radius $R_{\rm c} = \xi^2R_\lambda$. The compacted gas feeds a burst of star formation and the growth of the BH, as in earlier studies of compaction-driven BH growth~\cite{Lapiner:2021ufo,Dekel:2026pdi}. As in equilibrium, the reservoir is processed at the rate set by its star formation per free-fall time. Its continuity equation is
\be \label{eq:burst}
    \dot M_{\rm g,c} = - \dot M_{*,\rm c} - \dot M_{\rm BH,c} - \dot M_{\rm ej,c} \,,
\ee
with the three sinks being star formation, accretion onto the BH and ejection. The star formation rate takes the form of Eq.~\eqref{eq:mgas},
\be \label{eq:sf_burst}
  \dot M_{*,\rm c} = \epsilon_*^{\rm c}\,\frac{M_{\rm g,c}}{t_{\rm ff}(R_{\rm c})}\,,
\ee
with $\epsilon_*^{\rm c}$ the efficiency per free-fall time of the compacted gas. We fit $\epsilon_*^{\rm c}$ in Section~\ref{sec:fit}. The BH takes the fraction
\be \label{eq:BH_burst}
    \dot M_{\rm BH,c} = f_{\rm BH}^{\rm c}|\dot M_{\rm g,c}|
\ee
of the processed gas. We will fit $\epsilon^{\rm c}_*$ and $f^{\rm c}_{\rm BH}$ to the properties of the LRDs. While the burst feeds the nucleus above a threshold close to the Eddington rate, see Section~\ref{sec:thr}, the BH is wrapped in the envelope described in Section~\ref{sec:envelope}. The envelope confines the wind of the BH, so only the SNe eject gas:
\be \label{eq:ej_burst}
    \dot M_{\rm ej,c} = \lambda^*_{\rm ej}(R_{\rm c}) \dot M_{*,{\rm c}} \,,
\ee
with $\lambda^*_{\rm ej}$ as in equilibrium but evaluated at $R_{\rm c}$. Once the feeding falls below the threshold, the wind is free and blows out the rest of the compacted gas, see Appendix~\ref{app:master}.

Simulations find that gas is turned into stars less efficiently in the central regions of galaxies~\cite{Longmore:2012ta,Kruijssen:2013jva}, and that gas-rich mergers at high redshift enhance star formation only weakly~\cite{2017MNRAS.465.1934F}. We consider only the infall timescale, and not the cooling time, which is much shorter.~\footnote{The merger shocks the compacted gas to $10^{5}$--$10^{6}\,$K. The gas is so dense that it radiates this heat within about ten years~\cite{Sutherland:1993ec}, more than a thousand times faster than it falls. The gas of the halos we consider, below $\sim10^{11.5}M_\odot$ at $z>2$, reaches the galaxy in the cold mode~\cite{Dekel:2004un}.}

We now derive the timescale on which the reservoir is consumed. We neglect the share of the BH, $f_{\rm BH}^{\rm c}\ll1$. Substituting Eqs.~\eqref{eq:sf_burst}, \eqref{eq:BH_burst} and~\eqref{eq:ej_burst} into Eq.~\eqref{eq:burst}, we find that the reservoir decays as $\dot M_{\rm g,c} = -M_{\rm g,c}/t_{\rm eff}$, with the effective timescale
\be \label{eq:teff}
    t_{\rm eff} = \frac{t_{\rm ff}(R_{\rm c})}{\epsilon_*^{\rm c}\big[1+\lambda^*_{\rm ej}(R_{\rm c})\big]} \,.
\ee
We hold $t_{\rm ff}(R_{\rm c})$ at its value at $t_{\rm c}$, so the reservoir decays exponentially,
\be\label{eq:Mdepo}
M_{\rm g,c}(t) = M_{\rm g,0}\,e^{-(t-t_c)/t_{\rm eff}}
\ee
for $t>t_c$. While the compacted gas is consumed, fresh gas refills the disc. The disc forms stars again, at the rate $\dot M_{*,\rm ext}$ of Eq.~\eqref{eq:disc}. The BH, too, is fed by both modes,
\be \label{eq:bh_feed}
    \dot M_{\rm BH} = f_{\rm BH}^{\rm c}\,\frac{M_{\rm g,c}(t)}{t_{\rm eff}} + \dot M_{\rm BH,s} \,,
\ee
where the first term dominates during the envelope phase, so we neglect the second term in Eq.~(\ref{eq:bh_feed}). We assume that the envelope phase lasts while the Eddington ratio of the burst, $f_{\rm Edd}\equiv\dot M_{\rm BH}/\dot M_{\rm Edd}$, exceeds a threshold $f^{\rm thr}_{\rm Edd}$. We discuss this assumption in Section~\ref{sec:thr} and fit the threshold in Section~\ref{sec:fit}. The envelope confines the wind and lifts the Eddington limit of the disc, so the nucleus is limited only by its supply.

\subsection{Black holes and their seeds}
\label{sec:seeds}

The BH that a burst feeds has been growing in its host since its seed formed, and we follow it from that moment. Seeds of mass $m_{\rm seed}$ are assumed to form at $z_{\rm seed}$ in halos heavier than $M_{\rm seed}$. At later times they can form in every halo that reaches the same virial temperature, that is, when
\be \label{eq:seed}
    M = M_{\rm thr}(z)\equiv M_{\rm seed}\left(\frac{1+z}{1+z_{\rm seed}}\right)^{-3/2} .
\ee
Each such halo holds a seed with probability $f_{\rm occ}$. For $f_{\rm occ}=1$ every halo is seeded when it crosses the threshold. We require $m_{\rm seed}\leq0.1\,f_{\rm B}M_{\rm seed}$, a tenth of the baryons that the halo can hold, $M_*+M_{\rm g}<f_{\rm B}M$. These four parameters include both the light seeds left by the first stars and the heavy seeds formed by direct collapse in atomic-cooling halos~\cite{Inayoshi:2019fun}. After seeding, the BH follows the main progenitor of its host along the mean accretion history of Eq.~\eqref{eq:mdot_halo}. It grows through the smooth mode and through the bursts.
The mass of the BH in a host of mass $M$ at redshift $z$ follows a distribution, $P(\log M_{\rm BH}\,|\,M,z)$ that is set by how many bursts the host has had and at which spins.

\section{The black hole envelope}
\label{sec:envelope}

Before describing the LRDs, we first describe the envelope that forms around a BH that a burst feeds above the threshold. The envelope is what lets the burst feed the BH without regulation, and it is what we see.

The burst of Section~\ref{sec:burst} assumes that the BH accretes without its feedback acting on the compacted gas. We show that this agrees with the observational requirements of the LRDs: a red continuum without dust and X-ray weakness. One object meets all the conditions: an envelope of gas that the radiation of the BH supports. Its properties follow from two inputs, the Eddington luminosity and the temperature of the observed continuum, with no free parameters. We do not show how it forms, which would require detailed simulations of the disc. Instead, we show that our requirements on its formation are compatible with simulations of super-Eddington discs and that all the conditions of the envelope are self-consistent.

\subsection{The self-consistent envelope}
\label{sec:env_struct}

The Eddington rate of Eq.~\eqref{eq:t_Edd} corresponds to the luminosity
\be \label{eq:L_Edd}
    L_{\rm Edd} = \epsilon_{\rm r}\dot M_{\rm Edd}c^2 = \frac{4\pi GM_{\rm BH}m_{\rm p}c}{\sigma_{\rm T}} \,.
\ee
Gas that accretes onto the BH at an Eddington ratio $f_{\rm Edd}$ releases power $f_{\rm Edd}L_{\rm Edd}$, but above the Eddington rate not all of it escapes. Photons diffuse out of gas of optical depth $\tau$ at the speed $c/\tau$, while the gas flows in at the speed $v$. An inflow at the rate $\dot M_{\rm BH}$ has the density $\rho = \dot M_{\rm BH}/(4\pi r^2 v)$ and the optical depth $\tau \simeq \sigma_{\rm T}\rho\, r/m_{\rm p}$. The gas therefore carries the photons inwards faster than they diffuse out, $v > c/\tau$, inside the photon trapping radius~\cite{1978MNRAS.184...53B,Abramowicz:1988sp,Pacucci:2024tws}
\be \label{eq:r_tr}
    r_{\rm tr} \simeq \frac{\sigma_{\rm T}\dot M_{\rm BH}}{4\pi m_{\rm p} c} = \frac{f_{\rm Edd}}{2\epsilon_{\rm r}}\,r_{\rm S} \,,
\ee
with $r_{\rm S}$ the Schwarzschild radius. Simulations with radiation transport find this trapping as well~\cite{Ohsuga:2005bh,Sadowski:2015hia,Jiang:2017mbm}. Only the energy released by the gas before it reaches this radius escapes. Falling from far away to $r_{\rm tr}$, the gas gives up gravitational energy $GM_{\rm BH}/r_{\rm tr}$ per unit mass. With gas arriving at the rate $\dot M_{\rm BH}$, the luminosity that escapes is
\be \label{eq:L_esc}
    L \simeq \frac{GM_{\rm BH}}{r_{\rm tr}}\, \dot M_{\rm BH} = L_{\rm Edd} \,,
\ee
where the second step uses Eq.~\eqref{eq:r_tr} and the accretion rate cancels. A larger supply moves the trapping radius outward in proportion, so the luminosity that escapes stays the same. The accretion rate of the BH is therefore not limited, but the luminosity is. At $L_{\rm Edd}$ the force of radiation on the ionised gas, $\sigma_{\rm T}L/(4\pi r^2c)$ per electron, equals the pull of gravity, $GM_{\rm BH}m_{\rm p}/r^2$ per proton, at every radius, so the radiation can support the gas.

The balance between radiation and gravity holds at every radius, so it does not determine a size for the structure. The size is set where the balance fails, which is where the gas ceases to be ionised. Once hydrogen recombines, the free electrons that scatter the radiation are gone. The gas becomes transparent, so the support ends and the photons escape. This layer is the photosphere, $\tau\simeq1$, with an effective temperature $T_{\rm eff}=4000$--$6000\,$K. Simulations of super-Eddington flows find temperatures in this range, almost independently of the accretion rate~\cite{2025ApJ...994..113L}. 
This picture of the surface matches the JWST data well, since the continuum of the LRDs can be described as a black body of $T_{\rm eff}\simeq4500\,$K~\cite{Kido:2025vhx,Umeda:2025bha}. The gas at these temperatures is too cold to contribute to the pressure, so the structure is supported by the radiation alone.\footnote{The radiation carries the fraction $L/L_{\rm Edd}$ of the weight of the gas, and the gas pressure the rest. The share of the gas is the ratio of its temperature, at most $T_{\rm eff}(3\tau_{\rm env}/4)^{1/4}\sim 10^{4}\,$K at the base of the envelope, to the virial temperature at the photosphere, $GM_{\rm BH}\mu m_{\rm p}/(kR_{\rm ph})\sim 10^{8}\,$K, that is a few $10^{-4}$ for a $10^6M_\odot$ BH.}

For a roughly spherical surface that radiates as a black body, the luminosity and the temperature then fix the radius $R_{\rm ph}$ of the photosphere through the Stefan--Boltzmann law,
\be
    L_{\rm Edd} = 4\pi R_{\rm ph}^2\sigma_{\rm SB} T_{\rm eff}^4 \,,
\ee
with $\sigma_{\rm SB}$ the Stefan--Boltzmann constant. In units of the Schwarzschild radius, $x_{\rm ph} \equiv R_{\rm ph}/r_{\rm S}$, the photosphere lies at
\be \label{eq:xph}
    x_{\rm ph} \simeq 7.0\times10^{4} \left(\frac{M_{\rm BH}}{10^6 M_\odot}\right)^{-1/2} \left(\frac{T_{\rm eff}}{4500\,{\rm K}}\right)^{-2} ,
\ee 
which the bottom panel of Fig.~\ref{fig:envelope} places on a logarithmic scale. The photosphere of the envelope is about the size of the solar system. It is smaller than the dust sublimation radius at these luminosities~\cite{Nenkova:2008um}, so the continuum needs no dust reddening~\cite{Naidu:2025rpo}, as the lack of hot dust suggests~\cite{Setton:2025qpk}. This meets the first observational requirement, a red continuum without dust. The photosphere lies four orders of magnitude inside the stellar body, making the optical emission essentially point-like. At the few times the Eddington rate at which most LRDs are fed, the trapping radius of Eq.~\eqref{eq:r_tr} is three to four orders of magnitude smaller than the photosphere radius. 

We know the radius of the envelope but not yet how much gas it holds. The mass follows from requiring that the envelope be opaque, as a black body must be. As above, the photons diffuse out of the envelope at the speed $c/\tau_{\rm env}$, while the gas can respond at most at the escape velocity, $v_{\rm esc}(R_{\rm ph}) = c/\sqrt{x_{\rm ph}}$. If the photons are faster, the power that crosses the envelope in a dynamical time exceeds its binding energy~\cite{Kido:2025vhx}. The envelope is therefore bound only if
\be \label{eq:tauenv}
    \tau_{\rm env} \gtrsim \frac{c}{v_{\rm esc}(R_{\rm ph})}=\sqrt{x_{\rm ph}} \,.
\ee
An optical depth $\tau_{\rm env}$ corresponds to a mass per unit area of $\tau_{\rm env}\,m_{\rm p}/\sigma_{\rm T}$. Over the area $4\pi R_{\rm ph}^2$ of the photosphere, the envelope therefore holds at least the mass
\bea \label{eq:menv}
    M_{\rm env} &\simeq 4\pi R_{\rm ph}^2 \, \frac{\tau_{\rm env} m_{\rm p}}{\sigma_{\rm T}} \\
    &\gtrsim 1.8\times 10^{-3}\, M_{\rm BH} \left(\frac{M_{\rm BH}}{10^{6}M_\odot}\right)^{-1/4}
\eea
at $T_{\rm eff}=4500\,$K. With the mass fixed, we can check the two remaining requirements: the weakness in X-rays and the confinement of the wind of the BH. 

The column density of hydrogen through the envelope is 
\be \label{eq:dens_x}
    N_{\rm H} = \frac{\tau_{\rm env}}{\sigma_{\rm T}} \gtrsim 4.0\times10^{26}\,{\rm cm^{-2}} \left(\frac{M_{\rm BH}}{10^6 M_\odot}\right)^{-1/4} ,
\ee
at $T_{\rm eff}=4500\,$K. This is orders of magnitude more than what is needed to shield X-rays~\cite{Sacchi:2025xjk}. Simulations of super-Eddington discs reach the same conclusion~\cite{Pacucci:2024tws,Madau:2024fdv,Inayoshi:2024rav}. 

The same column that shields the X-rays also confines the wind of the BH. A free wind would carry the power $\dot E_{\rm AGN} = \epsilon_{\rm w}c^2\dot M_{\rm BH}$, with $\dot M_{\rm BH} = f^{\rm c}_{\rm BH}|\dot M_{\rm g,c}|$ in the burst, as in Section~\ref{sec:burst}. It would leave the burst undisturbed only if this were much less than the power needed to unbind the compacted gas as it is processed, $|\dot M_{\rm g,c}|\,v^2_{\rm esc}(R_{\rm c})/2$. This requires
\be\label{eq:wind_bound}
   \epsilon_{\rm w}f_{\rm BH}^{\rm c} \ll \frac{v^2_{\rm esc}(R_{\rm c})}{2\,c^2} \simeq (2\mbox{--}5)\times10^{-6} \,.
\ee
A free wind would violate this bound. During the super-Eddington phase its coupling is $\epsilon_{\rm w} = 1$, Section~\ref{sec:smooth}, and for the best-fit $f^{\rm c}_{\rm BH}$ it would carry a few thousand times the power needed to unbind the compacted gas. The burst could not proceed. Ref.~\cite{Kido:2025vhx} reached the same conclusion from the momentum of the outflow and a cosmological simulation of a major merger finds that such a wind prevents sustained super-Eddington accretion, which appears only when the feedback of the BH is switched off~\cite{Caleno:2026tqv}. The wind must therefore be confined.

Inside the envelope, the wind has to lift the gas above it. The weight of that gas is its mass, Eq.~\eqref{eq:menv}, times the gravitational acceleration of the BH at the photosphere,
\be\label{eq:weight_gas}
    W_{\rm env} = 4\pi R_{\rm ph}^2\, \frac{\tau_{\rm env}\, m_{\rm p}}{\sigma_{\rm T}}\, \frac{G M_{\rm BH}}{R_{\rm ph}^2} = \tau_{\rm env}\,\frac{L_{\rm Edd}}{c} \,,
\ee
where the radius cancels. The wind exerts on the gas a force, its thrust, equal to the momentum that it carries per unit time. For the power $\dot E_{\rm AGN} = \epsilon_{\rm w}c^2\dot M_{\rm BH}$ of Eq.~\eqref{eq:ej_energy} and a wind of speed $v_{\rm w}$, the thrust is
\be \label{eq:thrust}
    F_{\rm w} = \frac{2\dot E_{\rm AGN}}{v_{\rm w}} = \frac{2\,\epsilon_{\rm w}}{\epsilon_{\rm r}}\,\frac{c}{v_{\rm w}}\,f_{\rm Edd}\,\frac{L_{\rm Edd}}{c} \,,
\ee
where we used $\dot M_{\rm BH} = f_{\rm Edd}\,L_{\rm Edd}/(\epsilon_{\rm r}c^2)$. The wind is confined as long as $W_{\rm env} > F_{\rm w}$. With $\tau_{\rm env} = \sqrt{x_{\rm ph}}$, the minimum allowed by Eq.~\eqref{eq:tauenv}, we get the conservative condition on the Eddington ratio
\be \label{eq:thrust_mass}
    f_{\rm Edd} < \frac{\epsilon_{\rm r}}{2\,\epsilon_{\rm w}}\,\frac{v_{\rm w}}{c}\,\sqrt{x_{\rm ph}} \simeq \frac{13}{\epsilon_{\rm w}}\,\frac{v_{\rm w}}{c} \left(\frac{M_{\rm BH}}{10^6M_\odot}\right)^{-1/4} ,
\ee
where the last expression uses Eq.~\eqref{eq:xph}, $\epsilon_{\rm r} = 0.1$ and $T_{\rm eff}=4500\,$K. This requirement is met throughout the BH histories of the model, except in the first hyper-Eddington bursts of the light seeds. Capping the bursts at this limit leaves the masses of the BHs of the LRDs and their luminosity function unchanged, and changes their abundance at $z=4$--$8.5$ by less than $20\%$, and lowers it outside that range. 

In summary, the Eddington luminosity and the temperature at which hydrogen recombines fix the radius, the minimum mass and the column of the envelope. These give a red continuum without dust, hide the X-rays and confine the wind of the BH. The envelope is therefore self-consistent.

\subsection{Super-Eddington discs}
\label{sec:thr}

We assume that the envelope forms when a compaction event feeds the BH above a threshold, $f_{\rm Edd} > f^{\rm thr}_{\rm Edd}$, which we fit to the data in Section~\ref{sec:fit}. Here we discuss to what extent simulations of super-Eddington accretion support that assumption.

The compaction leaves the gas with the fraction $\xi^2$ of its angular momentum, so it reaches the nucleus through a disc. The disc is thin because the vertical pull of gravity compresses it. Where the luminosity that crosses the disc approaches $L_{\rm Edd}$, the radiation balances that pull, and the disc becomes geometrically thick, with a height comparable to its radius. The result is a torus with open funnels along its rotation axis~\cite{1978A&A....63..221A,Paczynski:1979rz}, as in the right panel of Fig.~\ref{fig:envelope}. Simulations with radiation transport find this structure above the Eddington rate, whatever the configuration of the magnetic field~\cite{Ohsuga:2005bh,Jiang:2014tpa,Sadowski:2015hia,Jiang:2017mbm,Zhang:2025uug,Zhang:2025poe}, and the turbulence that drives the accretion suppresses the instability of isolated tori~\cite{1984MNRAS.208..721P,Bugli:2017ihr}. The envelope is thus the rotating counterpart of the quasi-stars of Ref.~\cite{Begelman:2006db} and of the envelopes of Refs.~\cite{Kido:2025vhx,Begelman:2025upi}, and we keep the name.

The estimates of Section~\ref{sec:env_struct} apply to sightlines through the torus, which covers most of the sky. Seen from there, a super-Eddington disc radiates at about the Eddington luminosity~\cite{Kitaki:2021bbs}, as expected from the trapping of the photons. The outflow leaves along the funnels, while the gas keeps flowing in through the equatorial plane~\cite{Ohsuga:2005bh,Takeo:2017qbj,Takeo:2020vmm,Dai:2018jbr,Quadri:2025zvj}. It carries $15$--$50\%$ of the accreted mass~\cite{Jiang:2014tpa,Jiang:2017mbm,Kitaki:2021bbs}, or more~\cite{Ohsuga:2005bh,Hu:2022qnm}, and such losses are part of $f_{\rm BH}^{\rm c}$. We assume that it does not couple to the compacted gas, which lies in the plane of the torus, so the feedback of the BH does not disturb the burst.

Along a funnel the inner flow is exposed, so a source seen from there would appear blue. This geometry also underlies the unification model of Ref.~\cite{Madau:2026ekq}, in which the LRDs are the dust-reddened, high-inclination counterparts of the ``little blue dots'' (LBDs)~\cite{Brazzini:2026tnx} seen along the funnel. Here the red continuum comes instead from the photosphere of the envelope. Models of super-Eddington flows find that the corona inside the funnel is too cool to emit hard X-rays~\cite{Madau:2024fdv,Trinca:2026urz}, so a source seen through the funnel would also be weak in X-rays. Indeed, the broad-line emitters that are not LRDs are observed to be weak in X-rays~\cite{Kokubo:2024ukw}. In our picture they may be nuclei seen along the funnels, or envelopes too thin to be red. 

The simulations with radiation transport, cited above, support the envelope only in part. They follow the flow out to a few hundred $r_{\rm S}$~\cite{Kitaki:2021bbs}, well inside the photosphere, and are fed at tens of times the Eddington rate or more~\cite{Jiang:2014tpa,Jiang:2017mbm,Kitaki:2021bbs}, while those near the Eddington rate find thin discs~\cite{Zhang:2025uug}. To hold the mass of Eq.~\eqref{eq:menv} at the rates of most LRDs, the gas must also flow in far more slowly than in a steady thick disc~\cite{Shakura:1972te}. We assume that it does, and that the torus extends to the photosphere.

\subsection{The broad lines}
\label{sec:lines}

From most directions an observer sees the photosphere of the envelope, not the accretion flow inside it. Nothing of the inner flow comes out through $\tau_{\rm env}\simeq300$, and the continuum is the black body of the photosphere. This changes how the broad lines should be interpreted. 

The published masses of the BHs of the LRDs come from the virial estimator of Ref.~\cite{Reines:2013pia}:
\be \label{eq:reines}
    \frac{M}{M_{\odot}} = 3.7\times10^{6} \left(\frac{L_{{\rm H}\alpha}}{10^{42}\,{\rm erg\,s^{-1}}}\right)^{0.47} \left(\frac{{\rm FWHM}}{10^{3}\,{\rm km\,s^{-1}}}\right)^{2.06} ,
\ee
where $L_{{\rm H}\alpha}$ is the luminosity of the broad H$\alpha$ line and FWHM its full width at half maximum. The estimator is calibrated on the reverberation mapping of local AGNs~\cite{Bentz:2013wxa}. It rests on two assumptions. First, the lines form in a photoionised broad-line region whose radius is a function of the luminosity. Second, their width is a function of the orbital velocity at that radius. Neither holds in an LRD. There is no broad-line region outside the photosphere. So, the broadness of the line is not related to anything that orbits and thus to the mass inside that radius.

\begin{figure}
    \centering
    \includegraphics[width=\columnwidth]{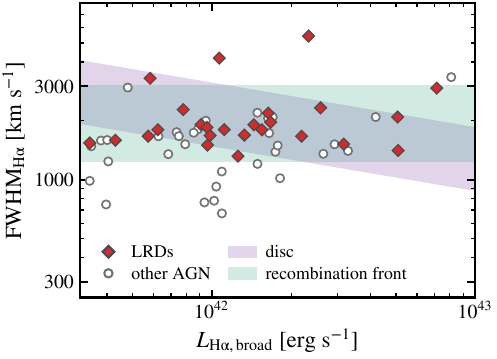}
    \caption{Observations of the width of the broad H$\alpha$ line against its luminosity, for the LRDs (red diamonds) and the other broad-line AGNs (open circles) of Ref.~\cite{2025arXiv251007376J}. Purple band: the prediction of the width of the lines for the published masses based on the virial reading of the LRD masses~\cite{Reines:2013pia}. Green band: the prediction of electron scattering in the recombination front, Eq.~\eqref{eq:fwhm_scat}.}
    \label{fig:fwhm}
\end{figure}

Following Ref.~\cite{2026Natur.649..574R}, we take the lines to form inside the envelope, in its recombination front. This is the layer, a few optical depths below the photosphere, in which hydrogen passes from neutral to ionised.~\footnote{The envelope has a mean density $n \simeq N_{\rm H}/R_{\rm ph}\simeq2\times10^{10}\,{\rm cm^{-3}}$. In thermal equilibrium the ionised fraction $x_{\rm e}$ of hydrogen follows from the Saha equation, $x_{\rm e}^2/(1-x_{\rm e}) = (2\pi m_{\rm e}kT/h^2)^{3/2}\,e^{-\chi/kT}/n$, with $\chi=13.6\,$eV. For a grey atmosphere, $T^4 = T_{\rm eff}^4(3\tau+2)/4$ with $T_{\rm eff}=4500\,$K, $x_{\rm e}$ rises from $0.1$ to $0.9$ between $5500$ and $7000\,$K, that is between $\tau\simeq2$ and $7$. The electron-scattering depth across this front, $\int x_{\rm e}\,\td\tau$, is $\simeq2$--$3$.} A photon emitted there in a Balmer line must cross the free electrons of the recombination front to escape, through an electron-scattering depth $\tau_{\rm es}$ of a few. It does so by a random walk of about $\tau_{\rm es}^2$ scatterings on average. Each scattering shifts its frequency, in a random direction, by the thermal speed of the electrons, $v_e = (2kT_e/m_e)^{1/2}$. The accumulated shift is then $\simeq\tau_{\rm es}\,v_e$, and the profile has exponential wings~\cite{1970ApJ...160...31W,Laor:2006pj}, with
\be
    {\rm FWHM} \simeq 2\ln2\,v_e\,\tau_{\rm es} = 2\ln2\left(\frac{2kT_e}{m_e}\right)^{1/2}\tau_{\rm es} \,.
\ee
The width thus depends only on the temperature of the electrons and on the scattering depth of the recombination front, and not on the mass of the BH. In the recombination front the electrons are at $T_e=6500$--$10^{4}\,$K, so
\be \label{eq:fwhm_scat}
    {\rm FWHM} \simeq (615\text{--}760)\,\tau_{\rm es}\,{\rm km\,s^{-1}}\,.
\ee
The observed widths, shown in Fig.~\ref{fig:fwhm}, need $\tau_{\rm es}\simeq2.4$--$3$. This is the scattering depth of the front itself, which the envelope fixes without any adjustment.

This changes what the estimator returns. The envelope radiates $L_{\rm Edd}$, Eq.~\eqref{eq:L_esc}, and we assume that it emits in H$\alpha$ the same fraction of its optical continuum as an ordinary broad-line AGN, so $L_{{\rm H}\alpha}=\eta\,L_{\rm Edd}(M_{\rm BH})$ with $\eta\simeq0.02$--$0.026$~\cite{Greene:2005nj}, for an optical continuum $L_{\rm Edd}/{\rm BC}$ with the bolometric correction ${\rm BC}=2.2$. With a width that does not depend on the mass, the estimator then gives $M_{\rm vir}\propto M_{\rm BH}^{0.47}$. It overestimates every enveloped BH, and the light ones the most. A BH of $10^{\fitHvLRDsingleTrue{}}M_\odot$ is read as $10^{\fitHvLRDsingleVir{}}M_\odot$, more than an order of magnitude heavier. A factor of three in $\eta$ changes this by only $0.2\,$dex. We compare this estimate with the published masses in Section~\ref{sec:mbh}.

Fig.~\ref{fig:fwhm} shows the FWHM of the LRDs and of the other broad-line AGNs of Ref.~\cite{2025arXiv251007376J}, against their H$\alpha$ luminosities. They can be read in two ways, as orbital motion around the BH, which is the virial reading, or as electron scattering. In the virial reading, a BH of fixed mass gives narrower lines when it is brighter, because its broad-line region lies farther out. The purple band shows this for the virial masses of the LRDs ($16$--$84\%$). The observed widths do not fall with the luminosity but are rather flat. A uniform refit of $29$ LRDs finds the same: at fixed H$\alpha$ luminosity the widths scatter by only $0.05\,$dex~\cite{Wang:2026jnm}. In the virial reading, this means that the brighter LRDs hold heavier BHs. In the scattering reading, it is expected: the widths lie in the green band, Eq.~\eqref{eq:fwhm_scat}, at every luminosity. The flat widths agree with scattering, but they do not prove it. A virial population whose masses grew as $\propto L_{{\rm H}\alpha}^{1/2}$ would show them too, and the ratios of several hydrogen lines in one bright LRD disfavour dominant scattering~\cite{2025MNRAS.544L.167B}. 

The argument rests on the envelope of Section~\ref{sec:env_struct} and on three numbers that are known only roughly. The scattering depth of the front and the temperature of its electrons come from the toy atmosphere above, known to within a factor of two or three, and the yield of H$\alpha$ is assumed. We have also not shown that the front emits the line and does not absorb it, which would need a model of the atmosphere beyond that used here.

\section{The LRDs of the model}
\label{sec:pop}

We now count the LRDs of the model. A galaxy is an LRD while three conditions hold:
\begin{enumerate}
    \item The Eddington ratio of the burst exceeds the threshold $f^{\rm thr}_{\rm Edd}$, so that the envelope forms;
    \item It is red, with a positive optical slope set by the envelope outshining the stars;    
    \item It is bright enough for the survey, $M_{5100}\lesssim-20$ for the data we fit.
\end{enumerate}

To apply the last two conditions we need the light of the envelope and of the stars. Whenever an envelope forms, it radiates as a black body from a photosphere at $T_{\rm eff} = 4500\,$K:
\be \label{eq:L_env}
	L_{\lambda,\rm env} = \frac{\pi L_{\rm Edd}(M_{\rm BH})}{\sigma_{\rm SB}T_{\rm eff}^4}\, B_\lambda(T_{\rm eff}) \,,
\ee
where $B_\lambda(T)$ is the Planck function. For $f^{\rm thr}_{\rm Edd}<1$ the nucleus is fed below the Eddington rate for part of the window. We then take its light to be the smaller of the accretion luminosity, $\epsilon_{\rm r}\dot M_{\rm BH}c^2$, and $L_{\rm Edd}$. The stars are a young population without attenuation. Their spectral luminosity is
\be \label{eq:L_stars}
    L_{\lambda,*} = \frac{c}{\lambda^2}\,\frac{f_* f_{\rm B} \dot M}{\kappa_{\rm UV}}\, \frac{L_*}{L_*^{(0)}} \,,
\ee
where the second factor converts the star formation rate of Eq.~\eqref{eq:dotMstar} into light, with the conversion factor $\kappa_{\rm UV}$ of Ref.~\cite{Urrutia:2025fvp}. The third rescales it to the stars present after the compaction: $L_*=L_{\rm c}+L_{\rm old}+L_{\rm ext}$ is given by Eq.~\eqref{eq:lights}, and $L_*^{(0)}$ is the same sum without the burst and with the disc undepleted. The brightness and the colour follow from the total spectral luminosity $L_\lambda = L_{\lambda,\rm env}+L_{\lambda,*}$. The galaxy is bright enough when
\be \label{eq:bright}
    L_{5100\,\text{\AA}} \geq L_\lambda\big|_{M_{5100}=-20} \simeq 5.0\times 10^{39}\,{\rm erg\,s^{-1}\,\text{\AA}^{-1}} \,,
\ee
and it is red if its optical slope is positive. We define the slope by $L_\lambda\propto\lambda^{\beta_{\rm opt}}$ between $4000\,$\AA\ and $5500\,$\AA, as in the selection of Ref.~\cite{Kocevski:2025tft}:
\be \label{eq:red}
    \beta_{\rm opt} = \frac{\ln\big[L_{5500\,\text{\AA}}/L_{4000\,\text{\AA}}\big]}{\ln(5500/4000)} > 0 \,.
\ee
For the $4500\,$K photosphere and the stars, with $L_{\lambda,*}\propto\lambda^{-2}$, this holds when the envelope outshines the stars at $5100\,$\AA\ by a factor $1.6$:
\be
    L_{5100\,\text{\AA},\rm env} \geq 1.6\, L_{5100\,\text{\AA},*} \,.
\ee

The compactions are triggered by major mergers, those with mass ratio $1/3\leq q\leq1$. We take the rate of halo mergers $\Gamma_{\rm merger}$ from the Extended Press--Schechter (EPS) formalism~\cite{Bond:1990iw,Lacey:1993iv}, as in Ref.~\cite{Urrutia:2025fvp} (see Appendix~\ref{app:eps}). This rate counts a merger when the companion crosses the virial radius of the host. Dynamical friction then takes a time $\Delta t_{\rm DF}$ to bring the two galaxies together~\cite{Boylan-Kolchin:2007bvo,Jiang:2007xd}. A halo merger at $t_{\rm h}$ therefore compacts the galaxy at
\be \label{eq:tdelay}
    t_{\rm c}=t_{\rm h}+\Delta t_{\rm DF}(M_{\rm h},q,t_{\rm h})\,,
\ee
where $\Delta t_{\rm DF}$ is the time that a companion of mass $qM_{\rm h}$, with $M_{\rm h}$ the mass of the host halo, takes to sink from $R_{\rm v}$ to the Plummer radius $R_\lambda$ of the host, Eq.~\eqref{eq:dt_df}. It is almost independent of mass and of the order of $100\,{\rm Myr}$.

We count as LRDs the compaction events that satisfy the three conditions at the time of observation, $t$. An event is specified by the halo merger that causes it and by the spin $\lambda$ of the host. A major merger of a halo of mass $M_0$ at $t_{\rm h}$ compacts the gas of the host at $t_{\rm c}$, Eq.~\eqref{eq:tdelay}, by which time the host has grown to $M = \bar M(t_{\rm c};M_0,t_{\rm h})$ along the mean accretion history of Eq.~\eqref{eq:mdot_halo}. At the time $t$ the host has the stellar mass $M_*$ and the half-light radius $R_*$ of Eq.~\eqref{eq:twocomp}, which depends on its spin. Integrating over the mergers and the spins, the number density of LRDs is
\begin{widetext}
\bea \label{eq:nlrd_dist}
    \frac{\td^2 n_{\rm LRD}(t)}{\td\ln M_*\,\td R_*} =& p_{\rm BH}  \int_{1/3}^{1} \td q \int \td\ln M_0 \int_0^{t} \td t_{\rm h}\,\frac{\td n}{\td\ln M_0}\,\frac{\td\Gamma_{\rm merger}}{\td q}\int\!\td\ln\lambda\,\frac{\td P}{\td\ln\lambda}\int\!\td m_0\,P(m_0\,|\,M,t_{\rm c}) \\
    &\times \Theta_{\rm LRD}(t-t_{\rm c};M,t_{\rm c},\lambda,m_0) \delta_{\rm D}\!\left[R_*-R_*(t-t_{\rm c};M,t_{\rm c},\lambda)\right]\delta_{\rm D}\!\left[\ln M_*-\ln M_*\big(\bar M(t;M_0,t_{\rm h}),t\big)\right] \, .
\eea
\end{widetext}
Here $\td n/\td\ln M_0$ is the number density of halos of mass $M_0$ at $t_{\rm h}$, and $\td\Gamma_{\rm merger}/\td q$ the rate of their mergers with mass ratio $q$. A fraction $p_{\rm BH}$ of these mergers compacts the gas. The same probability governs the earlier bursts of the host, and so enters also through $P(m_0\,|\,M,t_{\rm c})$. The spin distribution of the host, $\td P_\lambda/\td\ln\lambda$, is that of the regular galaxies, Eq.~\eqref{eq:spinscatter}. The host holds a BH of mass $m_0$ at $t_{\rm c}$ with the probability $P(m_0\,|\,M,t_{\rm c})$. This is the distribution of Section~\ref{sec:seeds}, which follows from the master equation of Appendix~\ref{app:master}. The two delta functions place the event at the radius and the stellar mass that it has at $t$.

The selection function $\Theta_{\rm LRD}$ is one while the event satisfies the three conditions, a time $t-t_{\rm c}$ after the compaction, and zero otherwise. It is their product:
\be \label{eq:theta_lrd}
    \Theta_{\rm LRD} = \Theta\big[f_{\rm Edd}-f^{\rm thr}_{\rm Edd}\big]\,\Theta_{\rm bright}\,\Theta_{\rm red}
\ee
with $\Theta_{\rm bright}$ and $\Theta_{\rm red}$ the conditions of Eqs.~\eqref{eq:bright} and~\eqref{eq:red}. All three depend on the mass $m_0$ of the BH, which is why Eq.~\eqref{eq:nlrd_dist} integrates over it. Integrating Eq.~\eqref{eq:nlrd_dist} over $R_*$ and $\ln M_*$ gives the number density of LRDs, $n_{\rm LRD}(t)$.

The luminosity functions follow in the same way, with the delta functions in size and stellar mass replaced by one in the magnitude,
\begin{widetext}
\bea \label{eq:lf}
    \phi_X(M_X,t) \equiv \frac{\td n_{\rm LRD}(t)}{\td M_X} = p_{\rm BH}\!\int_{1/3}^{1} & \td q \int \td\ln M_0 \int_0^{t} \td t_{\rm h}\,\frac{\td n}{\td\ln M_0}\,\frac{\td\Gamma_{\rm merger}}{\td q}\int\!\td\ln\lambda\,\frac{\td P_\lambda}{\td\ln\lambda} \\ &\times \int\!\td m_0\,P(m_0\,|\,M,t_{\rm c})\,\Theta_{\rm LRD}\,\delta_{\rm D}\!\left[M_X-M_X(t-t_{\rm c};M,t_{\rm c},\lambda,m_0)\right] ,
\eea
\end{widetext}
where $X={\rm opt},{\rm UV}$. The optical magnitude is that of the envelope, Eq.~\eqref{eq:L_env}, and so depends on the mass of the BH. The UV magnitude is that of the stars, Eq.~\eqref{eq:L_stars}.

\section{Fitting the LRD data}
\label{sec:fit}

\begin{figure*}
    \centering
    \includegraphics[width=\textwidth]{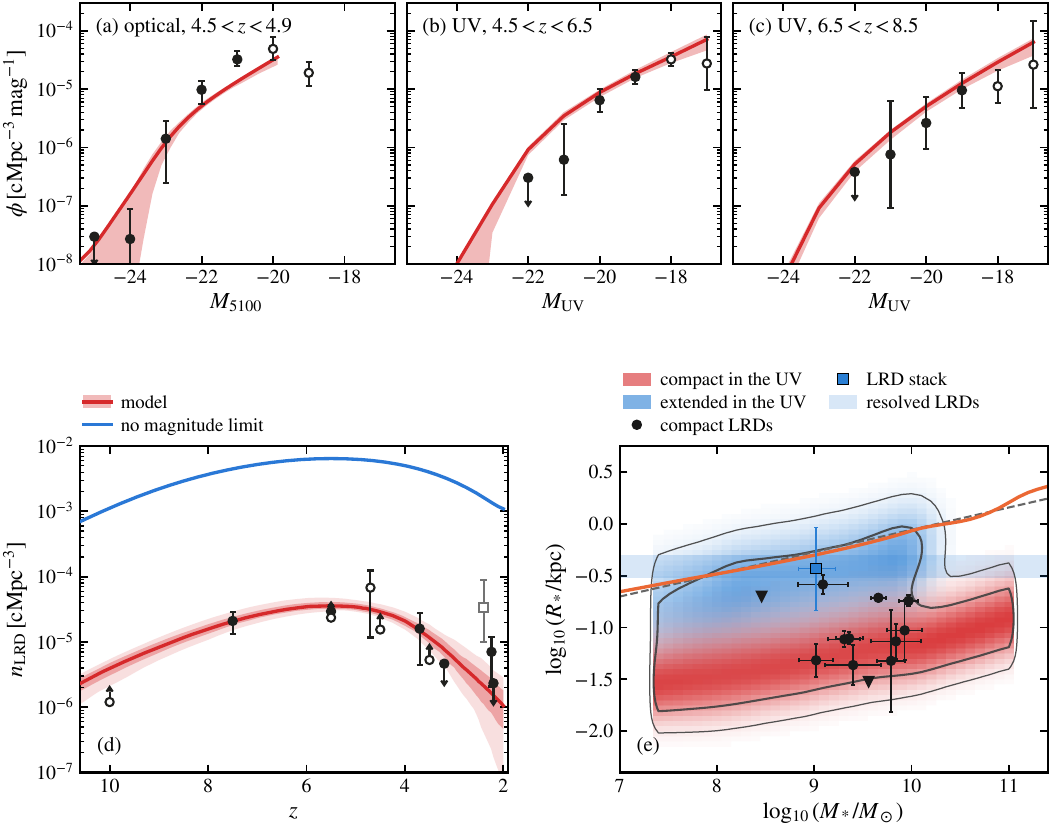}
    \caption{The data of the fit, (a)--(e), compared to the mean and $68\%$ and $95\%$ posteriors of the fit. From the top left to the lower right: in panel (a) we can see the optical luminosity function at $4.5<z<4.9$. (b,c) UV luminosity function in two redshift bins. (d) Comoving number density of LRDs. (e) Sizes of the LRDs of the model at $z=7$. In panel (d) we show in blue the prediction for LRDs that exhibit emissions extended in the UV, with the measurement of extended LRDs from Ref.~\cite{2026NatAs.tmp..179Z}, which is not fitted. The band of Ref.~\cite{2026arXiv260324700C} and the white points are also not fitted.}
    \label{fig:fitdata}
\end{figure*}

We fit the model to four data sets, shown in Fig.~\ref{fig:fitdata} together with the result of the fit. They are the sizes of the $12$ compact LRDs of Fig.~\ref{fig:fits}, their number density between $z=2$ and $10$, their optical luminosity function at $z\simeq4.7$, and their UV luminosity function in two redshift bins. The likelihood and the full posterior are given in Appendix~\ref{app:like}. In Table~\ref{tab:params} we collect the nine parameters with their priors, the posterior and the fiducial point. The fiducial point has values close to the maximum of the likelihood. We use the fiducial point throughout the paper to show individual BH histories.

\begin{table}
\caption{Parameters of the fit. The columns give the flat prior, the median and $68\%$ interval of the posterior, and the fiducial point.}
\label{tab:params}
\footnotesize\setlength{\tabcolsep}{3pt}
\begin{ruledtabular}
\begin{tabular}{lccc}
 & prior & posterior & fiducial \\
\hline
$\xi^2$ & $0.01$--$0.15$ & \fitXiTwoRow{} \\
$\log_{10}f_{\rm BH}^{\rm c}$ & $-5$ to $-1$ & \fitLogFBHcRow{} \\
$\log_{10}\epsilon_*^{\rm c}$ & $-5$ to $-1$ & \fitLogEpsCRow{} \\
$p_{\rm BH}$ & $0$--$1$ & \fitPBHRow{} \\
$\log_{10}f^{\rm thr}_{\rm Edd}$ & $-1$ to $2$ & \fitLogFthrRow{} \\
$z_{\rm seed}$ & $12$--$40$ & \fitZSeedRow{} \\
$\log_{10}(M_{\rm seed}/M_\odot)$ & $5$--$10$ & \fitLogSeedHaloRow{} \\
$\log_{10}(m_{\rm seed}/M_\odot)$ & $1$--$\log_{10}(0.1f_{\rm B}M_{\rm seed})$ & \fitLogSeedMassRow{} \\
$\log_{10}f_{\rm occ}$ & $-4$ to $0$ & \fitLogFoccRow{} \\
\end{tabular}
\end{ruledtabular}
\end{table}

\begin{figure}
    \centering
    \includegraphics[width=\columnwidth]{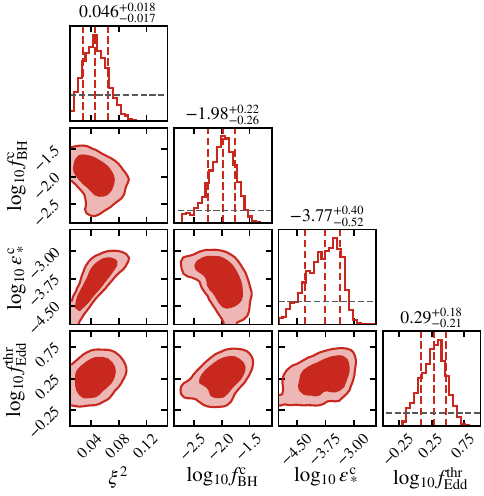}
    \caption{Posterior of the compactness $\xi^2$, the share of the BH in the burst $f_{\rm BH}^{\rm c}$, the efficiency of the burst $\epsilon_*^{\rm c}$ and the Eddington threshold $f_{\rm Edd}^{\rm thr}$, marginalised over $p_{\rm BH}$ and the four parameters of the seeds. We show the priors, taken from Table~\ref{tab:params} with black dashed lines, and the  $68\%$ and $95\%$ contours. The full posterior is shown in Fig.~\ref{fig:corner}.}
    \label{fig:cornermain}
\end{figure}

\subsection{The posterior}

Fig.~\ref{fig:cornermain} shows the posterior of the four parameters that set the burst and the envelope, and Fig.~\ref{fig:corner} the full one. The main results of the fit are the following.
\begin{enumerate}
    \item The compaction is severe: $\xi^2=\fitXiTwoPost{}$, so the gas keeps only about \fitXiKeep{} of its specific angular momentum. Simulations of gas-rich major mergers bring a large fraction of the gas within the central few hundred parsecs~\cite{Hopkins:2008gb,Capelo:2014gqa,Capelo:2016vif}, so a loss of this size is plausible.
    \item The compactness $\xi^2$ and the efficiency $\epsilon_*^{\rm c}$ of the burst are degenerate, since a denser reservoir (a smaller $\xi^2$) and a lower efficiency give the same burst. Both anticorrelate with the share of the BH in the burst, $f_{\rm BH}^{\rm c}$.
    \item The efficiency of the burst is low. Its value, $\epsilon_*^{\rm c}\simeq\fitEpsC{}$, is \fitEpsCFactorB{} below the $10^{-2}$ per free-fall time measured in the clouds of the Galaxy~\cite{Krumholz:2006jb,2019ARA&A..57..227K}, including the densest ones, those of the Galactic Centre~\cite{2017MNRAS.469.2263B}. Either the compacted gas forms stars less efficiently than any cloud we know, or the burst is attenuated, which we have not modelled.
    \item A fraction $p_{\rm BH}\simeq\fitPBH{}$ of the major mergers must compact the gas, so these are frequent enough to be the main trigger.
    \item The envelope forms close to the Eddington rate: the threshold is $f_{\rm Edd}^{\rm thr} = $\fitFthrSixtyEight{}. It correlates with $p_{\rm BH}$ and $f^{\rm c}_{\rm BH}$: a higher threshold shortens the envelope phase of every burst, and the fit restores the LRDs with more bursts and more gas for the BH.
    \item The data barely constrain the seed. Masses from $10$ to $10^{3}M_\odot$ fit almost equally well, and the posterior falls by only a factor of a few between $10^{3}$ and $10^{5}M_\odot$.
\end{enumerate}

The probability $p_{\rm BH}$ does not have to be unity. Compaction requires a gas-rich encounter on a low-angular-momentum orbit, and simulations find it in some mergers but not in every one~\cite{Lapiner:2023udw,Dekel:2013foa,2015MNRAS.450.2327Z,Tacchella:2016lnt}. Alternatively, $p_{\rm BH}$ corrects a bias of the merger rate. Our EPS rate of major mergers exceeds that of $N$-body simulations~\cite{Fakhouri:2010st} by a factor $1.5$--$1.8$. With this correction $p_{\rm BH}$ would saturate at $\fitPBHNbodyHigh{}$ if the event is assigned to the more massive progenitor. If it is assigned to the remnant, whose rate is higher, it would be $\fitPBHNbodyLow{}$.~\footnote{A similar probability that a halo merger ends in a merger of the BHs, is required by the nHz GW background~\cite{Ellis:2023oxs,Ellis:2024wdh}, although there it refers to all halo mergers and to much heavier BHs at low redshift.} Part of $p_{\rm BH}$ could also be the fraction of envelopes seen through the torus and not down a funnel.

Outside the range $f_{\rm Edd}^{\rm thr} = $\fitFthrSixtyEight{} the fit worsens quickly, for a different reason on each side. A higher threshold loses the lightest hosts, whose BHs the bursts feed only a few times above the Eddington rate, and a lower one lets the sub-Eddington tail of every burst fall in the window, so that the LRDs become far too abundant. The data also support the luminosity that we assign to the envelope. Refitting with a luminosity $F\,L_{\rm Edd}$: $F<1$, worsens the fit. A fainter envelope needs heavier BHs to reach the observed luminosities, with $f^{\rm c}_{\rm BH}$ growing about as $1/F$, but heavier BHs are fed at lower Eddington ratios, so fewer bursts form an envelope.

\subsection{Comparison with the data}

The model reproduces the evolution of the abundance with redshift, Fig.~\ref{fig:fitdata}(d): its rise from $z\simeq10$, its peak near $z\simeq\fitNlrdPeakZ{}$ and its decline to $z\simeq2$. The turnover does not come from the merger rate, which falls far more slowly than the abundance below its peak. It comes from the Eddington ratio of the bursts. Towards lower redshift the reservoirs are smaller and less dense while the BHs have grown, so in the halos above $\sim10^{10}M_\odot$ even a compaction brings too little supply to feed the BH above the threshold and form the envelope. The model has no parameter dedicated to this decline.

\begin{figure}
    \centering
    \includegraphics[width=\columnwidth]{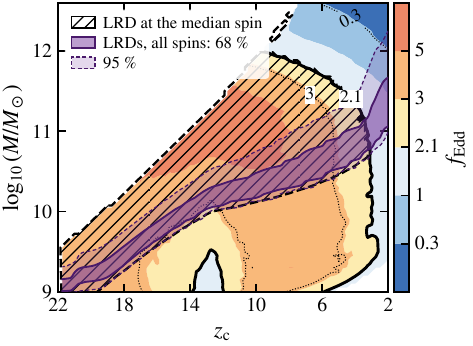}
    \caption{The colour-coded region shows the Eddington ratio at which a burst starts to feed the BH, as a function of the halo mass and the redshift of the compaction, for a merger of median spin and the median BH of the halos of that mass at the fiducial point. The solid line is the Eddington threshold, $f^{\rm thr}_{\rm Edd}=\fitFthrFid{}$. The hatched region is the parameter space for which such a merger qualifies as an LRD. The bound for light halo masses comes because the LRDs are not bright enough. The bound at low $z$ is because the halos do not provide sufficient gas to make the BH accrete above the threshold. We also show in purple the $68\%$ and $95\%$ of the hosts of the LRDs of the model from $z=2$ to the seeding redshift, $z=22$, over all spins and BHs, as a function of redshift.}
    \label{fig:edd}
\end{figure}

Fig.~\ref{fig:edd} shows where a compaction makes an LRD. The hatched region is that of a merger at the median spin. Its right-hand edge is the threshold, which closes the region towards low redshift. Its lower edge is the magnitude limit of the survey, since an LRD must be bright enough to be seen, which requires a BH of at least a few $10^{5}M_\odot$. Its upper left edge is the heaviest halo that the model follows at each redshift. A merger at lower spin compacts the gas further and feeds the BH faster, so it can make an LRD where the median one does not. The LRDs of the model, purple in the figure, therefore reach lower redshift than the hatched region, and their abundance declines down to $z\simeq2$ without vanishing, Fig.~\ref{fig:fitdata}(d).

\begin{figure*}
    \centering
    \includegraphics[width=\textwidth]{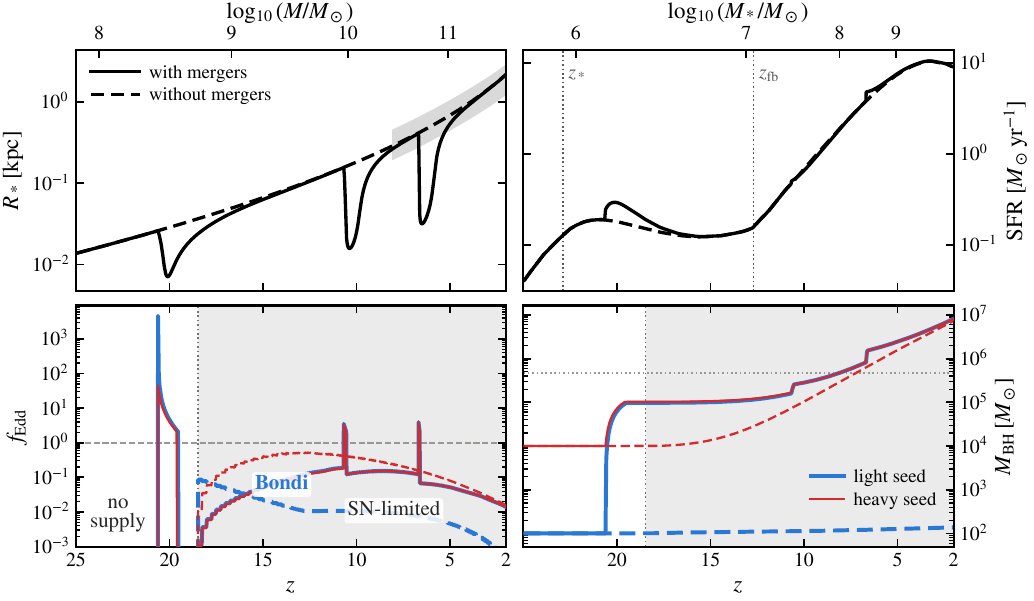}
    \caption{History of one galaxy of the model at the fiducial point. Its halo follows the mean EPS accretion rate of Appendix~\ref{app:eps} and reaches $M_*=10^{9}M_\odot$ at $z=5$; the upper axes give its halo and stellar mass at each redshift. In all panels, the solid lines show the history with three major mergers that compact the gas, at $z\simeq\fitEvoZmergA{}$, $10.7$ and $\fitEvoZmergB{}$, and the dashed lines show the same galaxy without mergers, which evolves through the smooth mode alone. \textit{Top}, in black: the stars, which are the same for any seed. Left: half-light radius; the grey band is the observed relation of Ref.~\cite{2025A&A...698A..30A} with its scatter, as in Fig.~\ref{fig:fits}. Right: star formation rate; $z_*$ and $z_{\rm fb}$ mark the changes in slope of $f_*(M,z)$, that come from the UV fit of Eq.~\eqref{eq:fstar_uvlf}. \textit{Bottom}, in colour: the BH, for a light seed of mass$10^{\fitEvoLightMseed{}}M_\odot$ (blue) and a heavy seed of mass $\fitEvoHeavyMseed{}M_\odot$ (red), both planted at $z=\fitEvoZplant{}$ in the same halo and with the same mergers. Left: Eddington ratio; the horizontal dashed line is the Eddington rate. Right: mass of the BH; above the horizontal dotted line the envelope is bright enough for the survey. With mergers the two seeds follow the same curve after the first compaction. The grey labels and the shading mark the regimes of the smooth mode of the light seed with mergers: it receives no gas before $z\simeq\fitEvoZsupply{}$ and is limited by the SNe afterwards. The blue label marks the regime of the light seed without mergers, limited by the Bondi capture of Eq.~\eqref{eq:bondi}.}
    \label{fig:evo}
\end{figure*}

The data are least certain at low redshift. The two estimates of Ref.~\cite{Ma:2025qna}, at $z=2.2$ and $3.2$, are upper limits. The value of Ref.~\cite{Kapoor:2026dcl} at $z=2.2$ rests on two objects, and lies $\fitAbTensionLin{}\sigma$ above the model in the logarithm. And two works find no decline: Ref.~\cite{Loiacono:2026rgo}, with five red broad-line emitters at $z=2.4$, the open square of Fig.~\ref{fig:fitdata}(d), which we do not fit; and Ref.~\cite{Euclid:2025rxc}, with photometric candidates that peak at $z\simeq1.5$--$2.5$.

The upper panels of Fig.~\ref{fig:fitdata} show the luminosity functions, Eq.~\eqref{eq:lf}. The optical one, where the flux is dominated by the emission from the envelope of the BHs, reproduces the measurements at $M_{5100}\simeq-22$ and $-23$. It is flatter than them: it lies $\fitOptResBright{}\,$dex above the brightest bin and $\fitOptResFaint{}\,$dex below the faintest. The burst produces both the optical and the UV light, so the fit cannot raise one without the other. The UV luminosity function is that of the stars. It reproduces the measurements of Ref.~\cite{Kokorev:2024kqm} in both redshift bins and lies above the faintest bins, which are incomplete. The stars of the LRDs are about a magnitude fainter in the UV than their envelopes in the optical, so the LRDs stay red, Eq.~\eqref{eq:red}.

The fit uses the sizes only through the $12$ compact LRDs of Fig.~\ref{fig:fits}. It compares them with the distribution of the compact LRDs of the model at each stellar mass, Eq.~\eqref{eq:lsize}. Over the posterior, that distribution contains all the detections, most of them inside its $68\%$ interval, and agrees with the two upper limits. It depends little on the stellar mass. Fig.~\ref{fig:fitdata}e shows all the LRDs of the model above the survey limit at $z=7$, whatever their size. In some the burst dominates the UV light of the stars, and the LRD is compact. In others the old body, the extended stars at $R_\lambda$, dominates, and the LRD is extended. We return to these two classes in Section~\ref{sec:twokinds}.

\subsection{The history of one galaxy}

Fig.~\ref{fig:evo} shows how the fitted model describes an illustrative galaxy. Without mergers, it stays in equilibrium, and its BH grows only through the smooth mode. A light seed captures too little of the diffuse gas, Eq.~\eqref{eq:bondi}. It also receives almost nothing while the SNe consume more than the cosmic supply, Eq.~\eqref{eq:nucleus}, so without mergers it keeps its mass. A heavy seed captures its supply and grows through the smooth mode, never above its Eddington rate. The two converge only through the bursts. The mergers are drawn with the rate of Eq.~\eqref{eq:gamma_host}. We chose a history with three of them, none at a change of regime of the smooth mode: one before the smooth mode brings any gas to the nucleus, one at $z\simeq11$ whose envelope is too faint for the survey, and one in the era of the LRDs. Each compacts the gas at the spin of the host and feeds the BH. In this example the spin is sampled once for the whole history, while the population model samples it at each burst, Appendix~\ref{app:master}.

\section{The spectrum of the LRDs}
\label{sec:spectrum}

We have not fitted the spectrum of the LRDs. It is the sum of the two components of Eqs.~\eqref{eq:L_env} and~\eqref{eq:L_stars}. We compare with the observed spectral flux density, $f_\lambda = L_\lambda/[4\pi (1+z) d_L^2]$, with $d_L$ the luminosity distance, which has the same shape as $L_\lambda$. The shapes of the two components are fixed, a black body for the envelope and $L_\lambda\propto\lambda^{-2}$ for the stars, so the spectrum depends on a single number: the ratio of the envelope to the stars at $5100\,$\AA, $r\equiv L_{5100,\rm env}/L_{5100,*}$. The colour condition, Eq.~\eqref{eq:red}, bounds $r$ from below. Normalised at $5100\,$\AA, the spectrum is
\be \label{eq:sed}
    \frac{f_\lambda}{f_{5100\,\text{\AA}}} = \frac{1}{1+r}\left[\left(\frac{5100\,{\rm\AA}}{\lambda}\right)^{2} + r\,\frac{B_\lambda(T_{\rm eff})}{B_{5100\,{\rm\AA}}(T_{\rm eff})}\right] .
\ee
The light of the stars falls towards the red as $\lambda^{-2}$, while that of the envelope, a black body at $4500\,$K, rises steeply through the near UV and the blue. Their sum therefore has a minimum in between, which gives the spectrum its V shape. Following the observations, we call the wavelength of this minimum the turnover. It lies slightly blueward of the wavelength at which the two components are equal.

\begin{figure}
    \centering
    \includegraphics[width=\columnwidth]{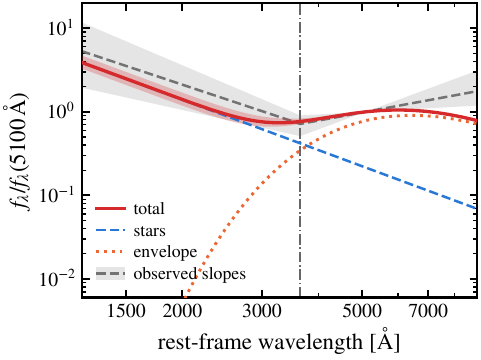}
    \caption{Predicted spectrum of the LRDs above the survey limit at $z=5$. Red is the prediction from our fit, while the posteriors from the broken power-law fit~\cite{Kocevski:2025tft} are shown in grey and the vertical dot-dashed line represents the Balmer limit.}
    \label{fig:sed}
\end{figure}

Fig.~\ref{fig:sed} shows the median spectrum of the LRDs of the model with its two components, the stars and the envelope, against the range of the observed slopes of Ref.~\cite{Kocevski:2025tft}, and Table~\ref{tab:sed} compares its main features with the observations. The band of the figure and the ranges of the table come from the distribution of $r$ among the LRDs of the model above the survey limit at $z=5$, each weighted by its contribution to the abundance. The model has the V shape of the observations. Its turnover falls about $400\,$\AA\ blueward of the Balmer limit, where the observed one lies~\cite{2025ApJ...995..118S,2026MNRAS.551g1567D}. It moves slightly redward at higher redshift.

\begin{table}
\caption{Spectrum of the LRDs of the model, median and $16$--$84\%$ range above the survey limit at $z=5$, against the observations. The depth of the V is taken between $1500$ and $5100\,$\AA, and $\beta$ is the slope of $f_\lambda\propto\lambda^{\beta}$. Observed values: turnover~\cite{2025ApJ...995..118S,2026MNRAS.551g1567D}, depth~\cite{Ma:2025wmv} and slopes~\cite{Kocevski:2025tft}.}
\label{tab:sed}
\footnotesize\setlength{\tabcolsep}{3pt}
\begin{ruledtabular}
\begin{tabular}{lcc}
 & model & observed \\
\hline
turnover (\AA) & \fitSedTurnover{} & $3646$; $3930\pm470$ \\
depth of the V (mag) & \fitSedDepth{} & $\simeq2$ \\
$\beta_{\rm opt}$ & \fitSedBetaOpt{} & $1.0$ ($0.3$--$2.0$) \\
$\beta_{\rm UV}$ & $-2$ & $-1.8$ ($-2.3$ to $-1.2$) \\
\end{tabular}
\end{ruledtabular}
\end{table}

{Although the model reproduces qualitatively the key features of the data,} we find that the V in the spectrum is shallower than observed, and the optical slope lies at the blue end of what we observe. We do not believe these to be problems; the reason is that many spectra are not fully resolved; how blue the optical tilt is depends on how much of the black-body spectrum is observed. Furthermore, we do not fit the temperature, and it is very possible that a different temperature would give a better fit. It has been suggested that the temperature we use is the one that the observed spectra prefer~\cite{2026MNRAS.551g1567D,Sun:2026snb}. For the UV we do not consider attenuation, which would redden the spectrum and possibly get it closer to the observed values. It could also explain why the star-formation efficiency, $\epsilon_*^{\rm c}$ in Section~\ref{sec:fit}, is so low. The position of the V that we find in our model is very close to the Balmer limit~\cite{2025ApJ...995..118S}. We do not model that dense gas in the envelope has a Balmer break of its own~\cite{Inayoshi:2025lsf,Kido:2025vhx,deGraaff:2025uvk,Naidu:2025rpo}. Its inclusion could help to explain why observations of the position of the V exhibit so little variation.

\section{Predictions}
\label{sec:pred}

The model also predicts properties of the LRDs that we did not fit: the sizes of those that are not compact, the clustering of LRDs, and their stellar and BH masses.

\subsection{Sizes: two kinds of LRDs}
\label{sec:twokinds}

The model does not require the LRDs to be compact, beyond the sizes of those for which the radius is resolved. We find that their sizes come in two kinds. The size distribution of Fig.~\ref{fig:fitdata}(e) has two ridges below $M_*\simeq10^{10}M_\odot$, with little in between. One lies at $R_*\simeq\fitBimodCompactR{}\,$kpc, and the other just below the relation of the regular galaxies. At $z=7$ the two ridges hold similar weights at every stellar mass. Over the posterior, the compact share falls only from $\fitBimodShareLow{}$ at $M_*\simeq10^{8}M_\odot$ to $\fitBimodShareHigh{}$ at $10^{10}M_\odot$.

\begin{figure}
    \centering
    \includegraphics[width=\columnwidth]{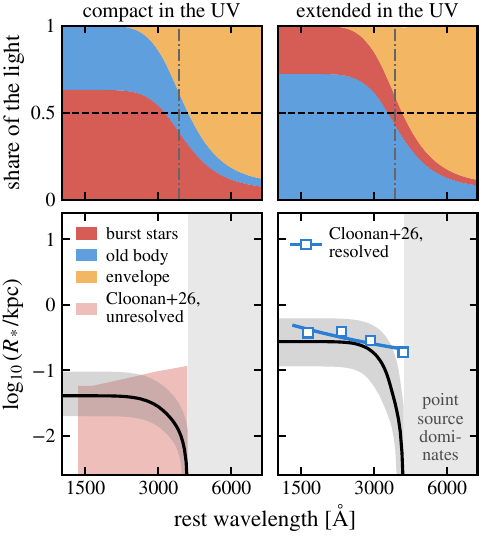}
    \caption{Predictions of the radius distribution as a function of the wavelength for the two kinds of LRDs. The left column corresponds to compact LRDs, while the right corresponds to the extended ones. In the top panel, we show for each wavelength which component of the LRD light dominates. We can see how, for the compact LRDs, the burst of stars dominates, while for the extended ones the new stars dominate. At sufficiently low frequencies, everything is point-like since it is dominated by the envelope. We also add the upper bounds on the sizes and the measured radius of the extended LRDs from Ref.~\cite{2026arXiv260324700C} (their Fig.~5).}
    \label{fig:bimodal}
\end{figure}

The two kinds arise because only the gas loses its angular momentum. An LRD therefore has two stellar components: the stars of the burst at $\xi^{2}R_\lambda$ and the old body at $R_\lambda$. The half-light radius of the pair, Eq.~\eqref{eq:halflight}, is that of whichever component holds more than half of the light. The light of the burst scales with the compacted gas, which forms stars at the slow rate $\epsilon_*^{\rm c}$ of Eq.~\eqref{eq:sf_burst}. The light of the old stars scales with $M_*$. The burst thus tends to win in the light hosts, where the gas fraction is high and the old population small, and to lose in the massive ones. The trend is weak, and both kinds occur at every stellar mass. Fig.~\ref{fig:bimodal} shows what the two kinds look like as a function of wavelength.

Nothing in the two kinds has been adjusted to the sizes of the extended LRDs. The compact sizes fix $\xi^{2}$. The mass at which the two kinds exchange is set by the gas fraction of the equilibrium and by $\epsilon_*^{\rm c}$, which the abundance and the luminosity functions fix. The two kinds differ only in the UV, because the envelope emits little below $\simeq3000\,$\AA. In the optical the envelope outshines the stars in both, Eq.~\eqref{eq:red}. There the half-light radius of every LRD is that of a point source, Fig.~\ref{fig:bimodal}, although a faint extended host remains around it.

There is tentative evidence for the two kinds. Ref.~\cite{2026arXiv260324700C} studies LRDs selected as compact in F444W, where the envelope dominates. It resolves about half of them at the Balmer break, with rest-UV half-light radii of a few hundred parsecs, and finds the rest unresolved. The stack of LRDs of Ref.~\cite{2026NatAs.tmp..179Z} also has an extended host once the nucleus is subtracted. Its stellar mass is one at which the extended kind has a sizeable weight in Fig.~\ref{fig:fitdata}e. The compilation of $12$ sizes that we fit belongs to the compact kind.

\begin{figure}
    \centering
    \includegraphics[width=\columnwidth]{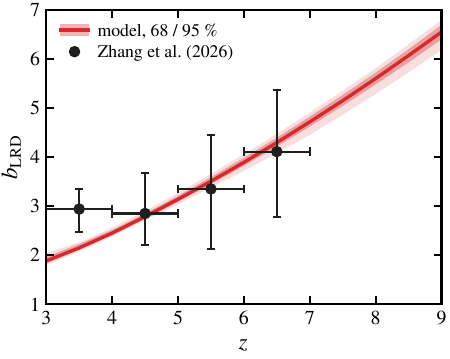}
    \caption{Linear bias of the LRDs of the model, Eq.~\eqref{eq:blrd}, with the $68\%$ and $95\%$ intervals of the posterior, compared with the measurements of Ref.~\cite{Zhang:2026beu}.}
    \label{fig:bias}
\end{figure}

\subsection{Clustering}
\label{sec:halo}

The LRDs of the model occupy a narrow range of halos, \fitHaloRange{}, a little lighter at higher redshift, see the purple band of Fig.~\ref{fig:edd}. The range is narrow for two reasons. A burst is bright enough to satisfy Eq.~\eqref{eq:bright} only in a halo massive enough to hold the gas and the BH that it needs. Above that mass, the mergers become rare. Only one in a few hundred of those halos holds an LRD at any time. Halos cluster according to their mass, so the halo mass fixes the clustering of the LRDs. If the LRDs are a random subset of the halos of their mass, and the merger that made them adds no clustering of its own, their linear bias is that of their hosts,
\be \label{eq:blrd}
    b_{\rm LRD}(z) = \frac{1}{n_{\rm LRD}}\int\td\ln M_{\rm h}\,\frac{\td n_{\rm LRD}}{\td\ln M_{\rm h}}\,b(M_{\rm h},z)\,,
\ee
where $\td n_{\rm LRD}/\td\ln M_{\rm h}$ is obtained from Eq.~\eqref{eq:nlrd_dist}, and
\be \label{eq:halo_bias}
    b(M_{\rm h},z) = 1+\frac{a\nu-1}{\delta_{c,0}}+\frac{2p}{\delta_{c,0}\left[1+(a\nu)^{p}\right]}
\ee
is the bias of a halo of that mass, from the peak-background split of the Sheth--Tormen mass function~\cite{Sheth:1999mn}. In it, $\nu=\delta_c^2(z)/\sigma^2(M_{\rm h})$ and $\delta_{c,0}=1.686$ are those of Appendix~\ref{app:eps}, and we take $a=0.707$ and $p=0.3$. The clustering of the LRDs has been measured on large scales by Ref.~\cite{Zhang:2026beu}, from the cross-correlation of $98$ spectroscopic LRDs with the galaxies around them. The model agrees with the clustering at $z=4$--$7$ and lies slightly below it at $z=3$--$4$. The same holds for the halo mass that they infer from it. Their abundance and clustering also favour hosts in virialised halos over primordial BH seeds~\cite{Hutsi:2026exo}, and they cannot share the halos of unobscured quasars of the same luminosity~\cite{Pizzati:2024prz}. 

\begin{figure}
    \centering
    \includegraphics[width=\columnwidth]{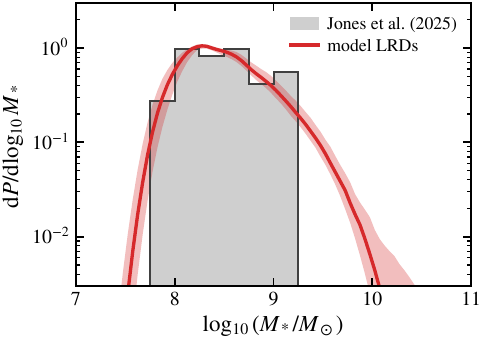}
    \caption{The median and $68\%$ interval of the posterior distribution of the stellar masses of the LRDs of the model (red), compared with those of the $29$ LRDs of Ref.~\cite{2025arXiv251007376J} (grey histogram).}
    \label{fig:mstar}
\end{figure}

\begin{figure*}
    \centering
    \includegraphics[width=\textwidth]{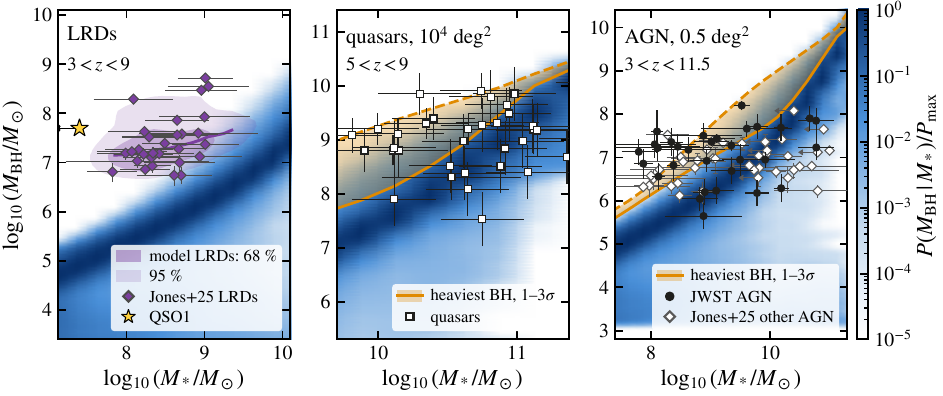}
    \caption{Masses of BHs compared with the stellar masses of their hosts. Blue: the probability distribution of the masses of the BHs of the model at each stellar mass, $P(M_{\rm BH}\,|\,M_*)$, over the posterior, normalised to its peak at each $M_*$, on the logarithmic colour scale of the bar. \textit{Left:} the LRDs of Ref.~\cite{2025arXiv251007376J} and QSO1, compared with the virial and stellar masses of the LRDs of the model, with regions holding $68\%$ and $95\%$ of them. \textit{Centre:} quasars compared with the heaviest BH of a quasar survey. \textit{Right:} the broad-line AGNs that are not LRDs, compared with the heaviest BH of a JWST field. The colored region shows the heaviest BH at $1\sigma$ and $3\sigma$; the band lies between them.}
    \label{fig:mbh}
\end{figure*}

\subsection{Stellar masses}
\label{sec:mstar}

The fit uses the stellar masses of the $12$ compact LRDs only to place their sizes, so the stellar masses of the LRDs are a prediction as well. The LRDs of the model are light galaxies, because the gas fraction, and with it the burst, is largest in the light hosts. Their stellar masses peak at $M_*\simeq10^{\fitMstarPeak{}}M_\odot$, and the compact LRDs that we fit are among the heaviest of their kind. Fig.~\ref{fig:mstar} compares the distribution of the model with the masses of the $29$ LRDs of Ref.~\cite{2025arXiv251007376J}, at their redshifts. The medians agree, $10^{\fitMstarMedian{}}$ and $10^{8.49}M_\odot$, and the two distributions are compatible within the width of either.

\subsection{Black hole masses}
\label{sec:mbh}

The fit uses no BH mass data, so the masses of the BHs are a prediction. Fig.~\ref{fig:mbh} compares them with the published masses of the LRDs, the quasars and the broad-line AGNs of JWST that are not LRDs. The comparison is not direct. A survey finds the heaviest BHs of its volume, not typical ones, and the virial mass of an LRD is not the mass of its BH.

Quasars and the other broad-line AGNs have no envelope in the model, so the virial estimator applies and their published masses can be compared with the blue distribution of Fig.~\ref{fig:mbh} directly. The quasars are centred on the relation of the model but scatter more widely around it. The AGNs in massive hosts, $M_*\gtrsim10^{9.5}M_\odot$, lie on the relation as well. Those in light hosts do not: below $M_*\sim10^{9}M_\odot$ they lie one to two orders of magnitude above its mean. The model underestimates the spread of the BH masses. Every halo of a given mass follows the same mean history and holds the same stellar mass, whereas a scatter in stellar mass at fixed halo mass would place some heavy BHs in light galaxies. The data add their own spread. The two masses are uncertain by $0.3$--$0.5\,$dex each, several stellar masses are upper limits, and surveys favour heavy BHs. Whether these effects account for the wider scatter of the quasars and the offset of the AGNs in light hosts remains to be shown. Selection is also relevant, above all for these AGNs. A broad line is detected only if it is bright and wide enough, which in the JWST samples corresponds to a BH of about $10^{6}M_\odot$ or more. In massive hosts the typical BH of the model is above this limit. In light hosts it is at or below it, so only the BHs far above the relation can be found. The published masses of such AGNs may also be too high. Like the LRDs, they are weak in X-rays~\cite{Kokubo:2024ukw}, and if they were enveloped their masses would be overestimated in the same way. For $14$ JWST broad-line AGNs, a joint fit of the broad lines and the X-ray non-detections with a super-Eddington disc model prefers BHs with masses $0.5$--$1.5\,$dex below the virial ones~\cite{Trinca:2026urz}. In our model, however, BHs fed above the Eddington rate are enveloped and red.

The LRDs are different because their BHs are enveloped. If the lines form in the recombination front, Section~\ref{sec:lines}, the estimator returns a mass set by the luminosity alone: a BH of $10^{\fitHvLRDsingleTrue{}}M_\odot$ is read as $10^{\fitHvLRDsingleVir{}}M_\odot$. The purple regions of the left panel show these virial masses for the LRDs of the model. To draw them we take the widths from the data, since the toy atmosphere of Section~\ref{sec:lines} fixes them only to within a factor of two or three. We use the $\fitMsLrdN{}$ observed widths of the LRDs of Ref.~\cite{2025arXiv251007376J} as the distribution of FWHM, and map the true masses of the LRDs of the model at each stellar mass, $P(M_{\rm BH}\,|\,M_*)$, through $M_{\rm vir}(M_{\rm BH},{\rm FWHM})$. The regions contain $\fitMsLrdInTwo{}$ of the $\fitMsLrdN{}$ LRDs at $95\%$. Since they take the observed widths as an input, this is a check of consistency, not an independent test. QSO1~\cite{2026Natur.653.1017J} lies $\fitHvTenQSOone{}\sigma$ above the heaviest BH of a JWST field, in a host lighter than those of the LRDs of the model. Apart from this, electron scattering cannot be responsible for the dynamical mass estimate, which agrees with the virial estimate. This suggests that it might come from another population.

\section{Conclusions}
\label{sec:conc}

We have proposed that the LRDs are regular galaxies whose gas has lost most of its angular momentum in a major merger. The sizes of the regular galaxies at $z=4$--$8$ follow from the spins of their halos. The LRDs are an order of magnitude smaller, and too abundant to be the low-spin tail of the same population. The model rests on established ingredients: sizes set by the spin, the compaction of the gas by mergers, and a galaxy in equilibrium with the accretion of its halo. To these we add two assumptions. First, a BH fed above a threshold Eddington ratio is wrapped in an envelope, which radiates at the Eddington luminosity as a black body of $4500\,$K and confines the wind of the BH. Second, the broad lines form in that envelope and are broadened by electron scattering, not by the mass of the BH. An LRD is then a compact galaxy whose envelope outshines its stars and is bright enough for the survey.

We fit the model jointly to the sizes of the compact LRDs, their abundance at $z=2$--$10$, and their optical and UV luminosity functions. The fit has four results. First, a fraction $\simeq\fitPBH{}$ of the major mergers compact the gas, which keeps only \fitXiKeep{} of its specific angular momentum. Secondly, the envelope forms close to the Eddington rate: the data place the threshold at \fitFthrSixtyEight{} times that rate, and the fit fails far from this range. Thirdly, the compacted gas forms stars slowly, $\epsilon_*^{\rm c}\simeq\fitEpsCConc{}$, and feeds the BH with \fitFBHc{} of the gas. Otherwise, the burst would outshine the envelope and the LRDs would be blue. Finally, the abundance peaks at $z\simeq\fitNlrdPeakZ{}$ and declines to $z\simeq\fitNlrdEndZ{}$ with no parameter set aside for it: at low redshift even a compaction feeds the BHs below the threshold. As for the seeds, \fitSeedConclusion{}.

The model also predicts observables that we did not fit. The spectrum is V-shaped, with its turnover close to the Balmer limit. There is a second kind of LRD, extended in the rest-frame UV and nearly as common as the compact one, because only the gas loses its angular momentum. In the rest-frame optical every LRD is a point source. The LRDs live in halos of \fitHaloRange{}, whose bias agrees with the measured one at $z=4$--$7$, and their stellar masses peak at $M_*\simeq10^{\fitMstarPeak{}}M_\odot$, as observed. Most BHs lie below the published masses. The quasars and the broad-line AGNs are rare, and \fitMsWithinThree{} of them lie within $3\sigma$ of the heaviest BH that the model predicts in the volume of their survey. The LRDs are too common for that. Their BHs are light, \fitLRDMbhRange{}, and their virial masses agree with the model only if the lines are broadened by scattering. The widths should then not depend on the mass or the luminosity of the BH, and the dynamical masses should lie an order of magnitude below the virial ones.

Finally, the model does not account for QSO1~\cite{2026Natur.653.1017J}, whose dynamical mass appears too high for its host, nor for a fraction of the broad-line AGNs, which may belong to another population. We  explore the implications of this picture for the seeds in a companion Letter.

\begin{acknowledgements}
We thank Peter Johansson, Alessandro Trinca, Fabio Pacucci and Gert Hütsi for insightful discussions. The work of J.E. and M.F. was supported by the United Kingdom STFC Grants ST/T000759/1 and ST/X000753/1. The work of V.V. and J.U. was supported by the Estonian Research Council grants TARISTU24-TK3, TARISTU24-TK10, and the Centre of Excellence programme TK202 of the Estonian Ministry of Education and Research. Claude was used to assist in coding and verifying grammar in the manuscript. All of Claude's outputs have been carefully reviewed, and we take full responsibility for all the code used in this work. 
\end{acknowledgements}

\appendix

\section{Halo and star-formation ingredients}
\label{app:eps}

The star formation efficiency $f_*(M,z)$ of Eq.~\eqref{eq:dotMstar} is parametrised as a broken power law with an exponential low-mass cut-off,
\be \label{eq:fstar_uvlf}
    f_*(M,z) = \epsilon \, \frac{\alpha_*+\beta_*}{\beta_*(M/M_c)^{-\alpha_*}+\alpha_*(M/M_c)^{\beta_*}} e^{-M_t/M} .
\ee
We take the parameters of $f_*$ from the fit to the UV luminosity function at $z=4$--$25$ of Ref.~\cite{Urrutia:2025fvp}. The parameters $\epsilon=0.39$, $M_c=3.9\times10^{11}\,M_\odot$ and $M_t=10^8\,M_\odot$ are constant with redshift. For $z<z_{\rm fb}=12.7$ the slopes are $\alpha_*=0.88$ and $\beta_*=0.40$. At higher redshifts the feedback that sets the slopes weakens, and both slopes fall linearly to zero at $z_*=22.9$. Above $z_*$ the efficiency is feedback-free, $f_*(M) = \epsilon\,e^{-M_t/M}$.

The integral of Eq.~\eqref{eq:dotMstar} is the mass in stars formed. It differs from the stellar mass inferred from observations for two reasons. First, Ref.~\cite{Urrutia:2025fvp} converts the UV luminosity into a star formation rate with the factor $\kappa_{\rm UV}$ of a Salpeter IMF. The stellar masses we compare with assume a Chabrier IMF instead. It has fewer low-mass stars, so for the same UV luminosity it implies $0.63$ times the star formation rate~\cite{Madau:2014bja}. Secondly, the measured stellar masses count only the stars still alive, while a fraction $0.41$ of the mass formed returns to the gas~\cite{Madau:2014bja}. We apply both corrections before comparing with the observations.

The halo statistics come from the Extended Press--Schechter (EPS) formalism, in the form derived in Ref.~\cite{Urrutia:2025fvp}. The mass function is that of Sheth and Tormen ellipsoidal collapse~\cite{Sheth:1999su},
\bea \label{eq:hmf}
    \frac{\td n}{\td\ln M} &= \rho_0\left|\frac{\td S}{\td M}\right|\,f(S)\, ,\\
    f(S) &= \frac{A\sqrt{a}}{\sqrt{2\pi}}\,\frac{\delta_c(z)}{S^{3/2}}
      \left[1+(a\nu)^{-p}\right]e^{-a\nu/2}\, ,
\eea
where $S=\sigma^2(M)$ is the variance of the linear density field on the mass scale $M$, $\nu = \delta_c^2(z)/S$ and $\rho_0$ is the comoving matter density. The threshold for collapse is $\delta_c(z) = \delta_{c,0}/D(z)$, with $\delta_{c,0}=1.686$ and $D(z)$ the linear growth factor, normalised to $D(0)=1$. The values $A=0.3222$, $a=0.8$ and $p=0.3$ are those fitted in Ref.~\cite{Urrutia:2025fvp}. The merger and accretion rates use instead the ellipsoidal-collapse barrier,
\be \label{eq:barrier}
    \delta_{\rm ell}(S,z) = \sqrt{q}\,\delta_c(z) \left[1+\beta\,(q\nu)^{-\alpha}\right],
\ee
with $q=0.707$, $\beta=0.485$ and $\alpha=0.615$. The expected mass gained per redshift interval gives the mean accretion rate,
\be \label{eq:mdot_halo}
    \dot M(M,z) = \sqrt{\frac{2}{\pi}} \left|\frac{\td z}{\td t}\right| \frac{\td\delta_{\rm ell}(S(M),z)}{\td z} \frac{\sqrt{S(M)-S(2M)}}{\left|\td S/\td M\right|}\, .
\ee
where $|\td z/\td t| = (1+z)H(z)$ converts the rate per unit redshift into one per unit time.

The major-merger rate per halo sums over the companions with a mass ratio above $1/3$,
\bea \label{eq:gamma_merger}
    &\Gamma_{\rm merger}(M_1,z) = \left[\frac{\td n}{\td\ln M}(M_1,z)\right]^{-1} \\
    &\,\,\times\!\int_{\ln (M_1/3)}^{\ln M_1}\!\!\!\td\ln M_2\,
      \frac{M_1}{M_f}\,\frac{\td n}{\td\ln M_p} \frac{\td P(M_p\!\to\!M_f)}{\td\ln M_f\,\td t} \,,
\eea
where $M_p=\min(M_1,M_2)$ is the accreted halo mass, $M_f=M_1+M_2$ is the remnant mass, and the factor $M_1/M_f=\partial\ln M_f/\partial\ln M_1$ converts the rate per unit $\ln M_f$ into one per halo of mass $M_1$. The last factor is the probability per unit time that a halo of mass $M_p$ becomes part of one of mass $M_f$:
\be \label{eq:ptr}
    \frac{\td P(M_p\!\to\! M_f)}{\td\ln M_f\,\td t} = \left|\frac{\td z}{\td t}\right|\,\frac{\td\delta_{\rm ell}}{\td z} \left|\frac{\td S_f}{\td\ln M_f}\right| p_{\rm tr}(S_p, S_f) ,
\ee
where $S_p = S(M_p)$, $S_f = S(M_f)$ and
\bea \label{eq:ptr2}
    p_{\rm tr}(S_p, S_f) &= \frac{1}{\sqrt{2\pi}}\,
    \frac{\left[1+(q\nu_p)^{-p}\right]\left[1+(a\nu_f)^{-p}\right]}{\left[1+(q\nu_f)^{-p}\right]\left[1+(a\nu_p)^{-p}\right]} \\
    &\quad\times \left[\frac{S_p}{S_f\,(S_p-S_f)}\right]^{3/2}
    \exp\!\left[-\frac{a\,(\nu_f-\nu_p)}{2}\right] ,
\eea
with $\nu_p = \delta_c^2(z)/S_p$ and $\nu_f = \delta_c^2(z)/S_f$.

The galaxies coalesce a time $\Delta t_{\rm DF}$ after their halos merge. We take this delay to be the time that the companion halo, of mass $qM$ with $1/3<q<1$, takes to sink by dynamical friction from $R_{\rm v}$ to the Plummer radius $R_\lambda$ of the host at the median spin, carrying its galaxy with it. For a circular orbit through the halo and the galaxy of the host, the drag of Ref.~\cite{Chandrasekhar:1943ys} gives
\be \label{eq:dt_df}
    \Delta t_{\rm DF}=\int_{R_\lambda}^{R_{\rm v}}\frac{v_{\rm c}^{3}\left(1+\td\ln v_{\rm c}/\td\ln r\right)\td r}{4\pi G^{2}qM\ln\Lambda\,\rho\, r\,\mathcal{B}(X)}\, ,
\ee
where $\rho$ and $v_{\rm c}$ are those of the halo and the stars, $\mathcal{B}(X)={\rm erf}(X)-2X{\rm e}^{-X^{2}}/\sqrt{\pi}$ and $X=v_{\rm c}/(\sqrt{2}\sigma)$. The dispersion $\sigma$ follows from the isotropic Jeans equation of the whole background, and $\ln\Lambda=\ln(1+1/q)$~\cite{Boylan-Kolchin:2007bvo}. Almost all of the delay is spent in the outer halo, so it depends little on the inner radius and scales with the halo dynamical time $R_{\rm v}/V_{\rm v}$. In reality the orbits are eccentric, which shortens the decay, so the circular orbit overestimates the delay. The overestimate is small, since we also neglect the tidal stripping of the companion, which lengthens it. Eq.~\eqref{eq:dt_df} gives $\Delta t_{\rm DF}\simeq100\,$Myr at $z\simeq6$, within the $70$--$150\,$Myr of the merging times calibrated on simulations for typical orbits~\cite{Boylan-Kolchin:2007bvo,Jiang:2007xd}.

\section{The half-light radius after compaction}
\label{app:halflight}

For a Plummer profile of half-light radius $a$, the fraction of the light seen inside a projected radius $R$ is $R^2/(R^2+a^2)$. A fraction $f_{\rm c}$ of the light is in the compact component, with $a=\xi^2R_\lambda$, and the rest in the extended one, with $a=R_\lambda$. The half-light radius of the whole object, $R_*=g\,R_\lambda$, is the radius at which the two fractions add up to one half,
\begin{equation}\label{eq:halflight}
    f_{\rm c}\,\frac{g^2}{g^2+\xi^4}+\left(1-f_{\rm c}\right)\frac{g^2}{g^2+1}=\frac12\,.
\end{equation}
whose positive root, $g^2 > 0$, gives Eq.~\eqref{eq:twocomp}.

At $t_{\rm c}$ the disc has no gas, $M_{\rm g,ext}(t_{\rm c})=0$, and forms no stars. We assume that the BH keeps its equilibrium accretion, Eq.~\eqref{eq:nucleus}. Substituting Eqs.~\eqref{eq:mgas} and~\eqref{eq:ej_energy} into the continuity equation, Eq.~\eqref{eq:continuity}, we find that the gas mass of the disc grows as
\be \label{eq:mdot_ext}
    \dot M_{\rm g,ext} = \big[1+\lambda^*_{\rm ej}(R_\lambda)\big]\left(f_*f_{\rm B}\dot M - \frac{\epsilon_* M_{\rm g,ext}}{t_{\rm ff}(R_\lambda)}\right) \,.
\ee
We take $\dot M$, $f_*$ and $t_{\rm ff}(R_\lambda)$ constant over the refill, which holds during the envelope phase. The disc then forms stars at the rate
\be \label{eq:disc}
    \dot M_{*,\rm ext} = \frac{\epsilon_* M_{\rm g,ext}}{t_{\rm ff}(R_\lambda)} = f_*f_{\rm B}\dot M\left[ 1 - e^{-(t-t_{\rm c})/t_{\rm eq}} \right] \,,
\ee
which approaches the equilibrium rate $f_*f_{\rm B}\dot M$ on the equilibration timescale
\be \label{eq:teq}
    t_{\rm eq} = \frac{t_{\rm ff}(R_\lambda)}{\epsilon_* \big[1+\lambda^*_{\rm ej}(R_\lambda)\big]} \,.
\ee
The total star formation rate of the galaxy is that of the burst plus that of the disc, $\dot M_* = \dot M_{*,\rm c} + \dot M_{*,\rm ext}$.

The three luminosities of Eq.~\eqref{eq:fc}, at a time $t$ after $t_c$, are
\bea \label{eq:lights}
    L_{\rm c}(t)&=\int_0^t\dot M_{*,\rm c}(t')\,\ell(t-t')\,{\rm d}t'\,,\\
    L_{\rm old}(t)&=\dot M_*\big[\mathcal{L}(t_{\rm old}+t)-\mathcal{L}(t)\big]\,,\\
    L_{\rm ext}(t)&=\int_0^t\dot M_{*,\rm ext}(t')\,\ell(t-t')\,{\rm d}t'\,.
\eea
Each is a star-formation history weighted by the light-to-mass ratio $\ell(\tau)$ of stars of age $\tau$. $L_{\rm c}$ is the light of the stars that form in the compacted gas, at the rate $\dot M_{*,\rm c}$ of the burst, Eq.~\eqref{eq:sf_burst}. $L_{\rm ext}$ is that of the disc at $R_\lambda$, at the rate $\dot M_{*,\rm ext}$ of Eq.~\eqref{eq:disc}. $L_{\rm old}$ is that of the stars already present, formed at the rate $\dot M_*$ of Eq.~\eqref{eq:dotMstar} over a time $t_{\rm old}=M^{\rm f}_*/\dot M_*$. Here $M^{\rm f}_*$ is the mass formed by $z_{\rm c}$, the living mass $M_*(M,z_{\rm c})$ divided by $0.37=0.63\times0.59$, the product of the two corrections of Appendix~\ref{app:eps}. The function $\mathcal{L}(\tau)=\int_0^{\tau}\ell(\tau')\,{\rm d}\tau'$ is the cumulative light-to-mass ratio. We take $\ell(\tau)$ from population synthesis~\cite{Bruzual:2003tq}. It is roughly constant for $\tau\lesssim3\,$Myr, while the most massive stars live, and falls as $\tau^{-\alpha}$ afterwards. The sizes we fit are measured in the rest-frame UV, Section~\ref{sec:sizes}, where the light fades faster than in the optical. We therefore take $\alpha\simeq1.3$, the UV value over $10\,$Myr--$1\,$Gyr, rather than the optical $\alpha\simeq0.7$.

\section{The master equation of the BHs}
\label{app:master}

We follow each halo along the mean accretion history of Eq.~\eqref{eq:mdot_halo}, which gives its mass $M(t)$ as a function of time for a given final mass. We call such a history a track. The stellar mass is a function of the track and the time, obtained by integrating Eq.~\eqref{eq:dotMstar} along it, so at a given redshift each track has one stellar mass.

On each track, we denote by $P(m,t)\,\td m$ the probability that the host holds a BH of mass $m$ at time $t$, and by $P_0(t)$ the probability that it holds none, with $P_0 + \int P\,\td m = 1$. Since a track fixes the mass $M$ of the host at each time, $P(m,t)$ is the $P(m\,|\,M,t)$ of the main text. A host of mass $M$ has been assembled from about $M/M_{\rm thr}(z)$ progenitors above the threshold mass of Eq.~\eqref{eq:seed}, each of which holds a seed with probability $f_{\rm occ}$, and it inherits a BH from any of them. Therefore
\be \label{eq:P0}
    P_0(t) = (1-f_{\rm occ})^{N_{\max}(t)} \,, \;
    N_{\max}(t) = \max_{t'\le t}\frac{M(t')}{M_{\rm thr}(z')} \,,
\ee
once the track has crossed the threshold, and $P_0 = 1$ before. 

Between bursts the BH grows at the rate of the smooth mode, $\dot m = \dot M_{\rm BH,s}(m,t)$. Bursts arrive at the rate $\Gamma(t) = p_{\rm BH}\,\Gamma_{\rm c}$, Eq.~\eqref{eq:gamma_host}, and take a BH of mass $m'$ to $m' + \Delta M_{\rm b}(m',\lambda,t)$, where $\lambda$ is the spin of the host at the burst. The distribution then obeys the master equation
\bea \label{eq:master}
    &\frac{\partial P(m,t)}{\partial t} = -\,\frac{\partial}{\partial m}\!\left[\dot M_{\rm BH,s}(m,t)\,P(m,t)\right] \\
    &\quad +\, \Gamma(t) \left[\int\!\td m'\,W(m|m',t)\,P(m',t) - P(m,t) \right] \\
    &\quad +\, S(t)\,\delta_{\rm D}(m-m_{\rm seed}) \,.
\eea
The first term is the growth by the smooth mode. The second moves the hosts that have a burst from their old mass to their new one, where $W(m|m',t)\,\td m$ is the probability that a burst takes a BH of mass $m'$ to a mass between $m$ and $m+\td m$,
\be \label{eq:kernel}
    W(m|m',t) = \int\!\td\ln\lambda\,\frac{\td P_\lambda}{\td\ln\lambda}\,\delta_{\rm D}\!\left[m - m' - \Delta M_{\rm b}(m',\lambda,t)\right] ,
\ee
with $\td P_\lambda/\td\ln\lambda$ the spin distribution. The third term plants the seeds, at the rate $S(t) = -\td P_0/\td t$, which is never negative. 

Eq.~\eqref{eq:master} is the master equation of a jump process with drift. The smooth mode is the drift, the bursts are the jumps, which enter through a Kolmogorov--Feller term, and the seeding is a source. Two approximations enter it. The spin of the host is drawn independently at each burst. And the equation follows only the mass of the BH, so it gives each burst the full reservoir of Eq.~\eqref{eq:mgas}, even if an earlier burst has emptied the disc shortly before.

We solve Eq.~\eqref{eq:master} numerically on a grid. There are $175$ tracks, with masses from $10^{7.6}$ to $10^{14.9}M_\odot$ at $z=2$. Each track is sampled at $199$ redshifts, labelled by $k$, from $z=40$ to $2$, with $\Delta z = 0.25$ above $z=13.5$ and $0.125$ below. This gives $198$ steps, and $\Delta t$ is the time that a step lasts. The BH mass is divided into bins of $0.05\,$dex. At step $k$ the state of a track is the probability $P_k(m)$ that the host holds a BH in the bin $m$, and the probability $P_{0,k}$ that it holds none, from Eq.~\eqref{eq:P0}. Each bin carries the mean of $\log m$ over its content, so that the bins do not diffuse. Over a step the smooth mode adds $\Delta M_{\rm s}(m) = \dot M_{\rm BH,s}\,\Delta t$. In the three cases of Eq.~\eqref{eq:BH_smooth} we replace $\dot M_{\rm Edd}\,\Delta t$ by the Eddington growth $m\,[\exp(\Delta t/t_{\rm Edd})-1]$, and we cap the result at the Bondi capture of the step, Eq.~\eqref{eq:bondi}, with $m$ at its start. The host has a burst with probability $p_k = \Gamma\,\Delta t$. We replace the integral over the spin in Eq.~\eqref{eq:kernel} by a sum over three Gauss--Hermite nodes $\lambda_j$ with weights $w_j$, and take the reservoir of Eq.~\eqref{eq:mgas} at each node. To first order in $\Delta t$, Eq.~\eqref{eq:master} then becomes
\bea \label{eq:master_disc}
    P_{k+1}(m) &= \sum_{m'} P_k(m')\,\Big[(1-p_k)\,\delta_{m,\,m'_{\rm s}} \nonumber\\
    &\quad + p_k\sum_j w_j\,\delta_{m,\,m'_{\rm s}+\Delta M_{\rm b}(m'_{\rm s},\lambda_j)}\Big] \nonumber\\
    &\quad + \left(P_{0,k}-P_{0,k+1}\right)\delta_{m,\,m_{\rm seed}} \,,
\eea
where the sum runs over the bins, $m'_{\rm s} = m' + \Delta M_{\rm s}(m')$ is the mass after the smooth mode, and $\delta_{m,x}$ is one if $x$ falls in the bin $m$ and zero otherwise. The first term in the brackets is a host without a burst, which grows only by the smooth mode. The second is a host with a burst, which grows by the smooth mode and then by the gain of the burst at its spin. The last term plants the new seeds. The probability is conserved to $10^{-11}$, and one history of all the tracks takes $0.06\,$s.

A burst that finds a BH of mass $m$ in a host with the reservoir $M_{\rm g}$ feeds it at the rate of the first term of Eq.~\eqref{eq:bh_feed}, $f_{\rm BH}^{\rm c}M_{\rm g}\,e^{-t/t_{\rm eff}}/t_{\rm eff}$, with $t$ the time since the compaction. The Eddington ratio starts at
\be \label{eq:f0}
    f_0 = \frac{f_{\rm BH}^{\rm c}M_{\rm g}}{m}\,a \,, \qquad a \equiv \frac{t_{\rm Edd}}{t_{\rm eff}} \,,
\ee
and falls as the reservoir decays and the BH grows. If $f_0 > f^{\rm thr}_{\rm Edd}$ an envelope forms, and it lasts until the ratio has dropped to the threshold. By then the BH has grown to
\be \label{eq:Mend}
    M_{\rm end} = \left(m+f_{\rm BH}^{\rm c}M_{\rm g}\right)\frac{a}{a+f^{\rm thr}_{\rm Edd}} \,,
\ee
and the reservoir still holds
\be \label{eq:Mrem}
    M_{\rm g,rem} = \frac{f^{\rm thr}_{\rm Edd}}{a+f^{\rm thr}_{\rm Edd}}\,\frac{m+f_{\rm BH}^{\rm c}M_{\rm g}}{f_{\rm BH}^{\rm c}} \,.
\ee
If $f_0 \le f^{\rm thr}_{\rm Edd}$ no envelope forms, the BH does not grow in this phase, and $M_{\rm g,rem} = M_{\rm g}$. In both cases the wind is then free and empties what is left of the reservoir. The BH keeps its share of it, or the part that the wind cannot unbind if that is smaller, so that
\bea\label{eq:gain}
    \Delta M_{\rm b}&=\max(M_{\rm end}-m,\,0) \nonumber\\
    &\quad+\min\!\left[f_{\rm BH}^{\rm c},\,\frac{1}{1+\lambda^{\rm BH}_{\rm ej}(R_{\rm c})}\right]M_{\rm g,rem}\,,
\eea
with $\lambda^{\rm BH}_{\rm ej}(R_{\rm c})=2\epsilon_{\rm w}c^2/v^2_{\rm esc}(R_{\rm c})$. The coupling is that of the free wind when the envelope phase ends, Section~\ref{sec:smooth}. For $f^{\rm thr}_{\rm Edd}>1$ the BH is then still fed above the Eddington rate, so $\epsilon_{\rm w}=1$, and otherwise $\epsilon_{\rm w}=5\times10^{-3}$. With $\epsilon_{\rm w}=1$ the wind unbinds the rest of the reservoir long before the feeding falls below the Eddington rate, and the BH keeps almost none of it. Both $M_{\rm g}$ and $t_{\rm eff}$ depend on the spin $\lambda$ of the host at the burst, which is how $\Delta M_{\rm b}(m,\lambda,t)$ enters Eq.~\eqref{eq:kernel}.

The bursts are the compactions of Eq.~\eqref{eq:tdelay}. A compaction at the time $t_{\rm c}$ with a companion of mass ratio $q$ comes from a halo merger at the earlier time $t_{\rm h}$ that solves
\be \label{eq:th}
    t_{\rm c} = t_{\rm h} + \Delta t_{\rm DF}(M,q,z_{\rm h}) \,,
\ee
with $M$ the mass of the track at $t_{\rm h}$. The rate of compactions per host is therefore that of the halo mergers of the track, Eq.~\eqref{eq:gamma_merger}, carried from $t_{\rm h}$ to $t_{\rm c}$,
\be\label{eq:gamma_host}
    \Gamma_{\rm c}(t_{\rm c}) = \int_{\ln(1/3)}^{0}\!\td\ln q\,\frac{\td\Gamma_{\rm merger}}{\td\ln q}(M,t_{\rm h})\left(\frac{\td t_{\rm c}}{\td t_{\rm h}}\right)^{-1} .
\ee
The Jacobian accounts for the stretching of the time interval between the two events, so that their number is conserved. For $\Delta t_{\rm DF}=0$, $\Gamma_{\rm c}$ is the $\Gamma_{\rm merger}$ of Eq.~\eqref{eq:gamma_merger}.

Inside the window of Eq.~\eqref{eq:theta_lrd} the BH is fed by the burst alone, Eq.~\eqref{eq:bh_feed}, at a rate that does not depend on its mass. A time $\tau=t-t_{\rm c}$ after the compaction it has therefore gained
\be \label{eq:dm_window}
    \Delta m(\tau) = f_{\rm BH}^{\rm c}M_{\rm g}\left(1-e^{-\tau/t_{\rm eff}}\right) ,
\ee
whatever its mass $m_0$ at the compaction, and each condition of Eq.~\eqref{eq:theta_lrd} is a bound on $m_0$. The Eddington ratio, $f_{\rm BH}^{\rm c}M_{\rm g}\,a\,e^{-\tau/t_{\rm eff}}/[m_0+\Delta m(\tau)]$, exceeds the threshold only below a mass $m_{\rm hi}(\tau)$. The envelope, whose luminosity is $L_{\rm Edd}(m_0+\Delta m)$, is bright enough and outshines the stars only above a mass $m_{\rm lo}(\tau)$. The integral over $m_0$ in Eq.~\eqref{eq:nlrd_dist} thus runs only between $m_{\rm lo}$ and $m_{\rm hi}$, and we compute it exactly from the solution of Eq.~\eqref{eq:master}.

\section{The likelihood and the full posterior}
\label{app:like}

The log-likelihood of the fit of Section~\ref{sec:fit} is the sum
\be \label{eq:ltot}
    \ln{\cal L} = \ln{\cal L}_{\rm size} + \ln{\cal L}_{\rm ab} + \ln{\cal L}_{\rm opt} + \ln{\cal L}_{\rm UV} \,,
\ee
with one term for each data set: the sizes of the LRDs, their abundance, and their optical and UV luminosity functions.

\emph{Sizes.} The sizes are those of the compilation of Fig.~\ref{fig:fits}. For each LRD $i$, of radius $R_i$ and stellar mass $M_*^i$, we form $X_i=\log_{10}[R_i/R_{\bar\lambda}(M_*^i,z=7)]$, with the published stellar masses. The model enters through $P(X\,|\,M_*)$, the distribution of $X$ that Eq.~\eqref{eq:nlrd_dist} gives at $z=7$ and fixed $M_*$, normalised to unity. It counts the LRDs with every condition of Eq.~\eqref{eq:theta_lrd} except the brightness. It is also restricted to compact objects, $R_*<0.3\,$kpc. The restriction matches the compilation, which contains only dots. The $10$ detections and $2$ upper limits then contribute
\bea \label{eq:lsize}
    \ln{\cal L}_{\rm size} =& \sum_{i\in{\rm det}}\ln\!\int\!\td X\,p_i(X_i-X)\,P(X\,|\,M_*^i) \\
    &+\sum_{i\in{\rm lim}}\ln\!\int\!\td X\,
      \Phi\!\left[\frac{X_i-X}{\delta_{\rm lim}}\right]P(X\,|\,M_*^i)\, ,
\eea
where $p_i$ is the distribution of the measurement error of $X_i$, $\Phi$ the cumulative normal distribution and $\delta_{\rm lim}$ the uncertainty of the limits. Two errors are not propagated. The errors of the published stellar masses move $X_i$ through $R_{\bar\lambda}(M_*)$ by less than the errors of the sizes. The systematic of the nucleus--host decomposition is larger, up to $\sim2\,$dex for some objects, and would move $X_i$ by up to $0.5\,$dex.

\emph{Abundance.} The number densities are those of the compilation of Ref.~\cite{Kapoor:2026dcl} at $z=2.2$--$10$, checked against their primary references and brought to $M_{5100}\simeq-20$. They are of three kinds. There are five measurements, from Refs.~\cite{Kapoor:2026dcl} at $z=1.9$--$2.6$, \cite{Rinaldi:2026kyi} at $z=2$--$4.5$, \cite{Kokorev:2024kqm} at $z=4.5$--$4.9$, with the bright end of Ref.~\cite{Ma:2025wmv}, and \cite{Kocevski:2025tft} at $z=4.5$--$6.5$ and $6.5$--$8.5$. There are the upper limits of Ref.~\cite{Ma:2025qna} at $z=2.2$ and $3.2$, photometric and not corrected for contamination. There are also the lower limits of Refs.~\cite{2026ApJ...999...31Z} at $z=3.5$, $4.5$ and $5.5$, not corrected for the detectability of the broad line, and~\cite{2025ApJ...995...21T} at $z\simeq10$. 
We omit the measurement at $z=4.5$--$4.9$. It is the integral of the optical luminosity function that we fit below. The other number densities $n_k$ contribute in the logarithm,
\bea \label{eq:lab}
    \ln{\cal L}_{\rm ab} &= -\frac{1}{2}\sum_{k}\frac{\Delta_k^{2}}{\sigma_k^{2}}\, ,\\
    \Delta_k &= \begin{cases} \log_{10}n_k-\log_{10}\hat n_k\,, & \text{measurements},\\ \max\big(\log_{10}\hat n_k-\log_{10}n_k,\,0\big)\,, & \text{upper limits},\\ \max\big(\log_{10}n_k-\log_{10}\hat n_k,\,0\big)\,, & \text{lower limits},\end{cases}
\eea
with $\hat n_k\equiv \bar n_{\rm LRD}(z_k)$. Here $\sigma_k$ is the logarithmic error of each datum on the side of the model, from the asymmetric intervals of the compilation, and $0.3\,$dex where the interval reaches zero. The model enters through $\bar n_{\rm LRD}(z_k)$, Eq.~\eqref{eq:nlrd_dist} integrated over $R_*$ and $\ln M_*$ and averaged over the redshift bin of each measurement.

\emph{Optical luminosity function.} The optical light is that of the envelope, Eq.~\eqref{eq:L_env}, so the optical luminosity function measures the masses of the BHs. We fit that of Ref.~\cite{Ma:2025wmv} at $4.5<z<4.9$, including its normalisation,
\bea\label{eq:lopt}
    \ln{\cal L}_{\rm opt} = -\frac{1}{2}\sum_{j}\frac{\left[\log_{10}\phi_j-\log_{10} \bar\phi_{\rm opt}(M_j)\right]^2}{\sigma_j^2} \,,
\eea
where $\phi_j$ is the measured density in the bin $M_j$ and $\bar\phi_{\rm opt}$ is the model one, Eq.~\eqref{eq:lf} for $X=5100\,$\AA\, averaged over $4.5<z<4.9$. The error $\sigma_j$ of each bin is taken on the side of the model. We add the upper limit at $M_{5100}=-25$, with $\sigma_j=0.3\,$dex, only where the model exceeds it.

\emph{UV luminosity function.} The UV light is that of the stars, so the UV luminosity function measures the burst. We fit that of Ref.~\cite{Kokorev:2024kqm} at $4.5<z<6.5$ and $6.5<z<8.5$, including its normalisation. We use the bins $M_{\rm UV}=-21$, $-20$ and $-19$,
\be \label{eq:luv}
    \ln{\cal L}_{\rm UV} = -\frac{1}{2}\sum_{j}\frac{\left[\log_{10}\phi_j-\log_{10} \bar\phi_{\rm UV}(M_j)\right]^2}{\sigma_j^2}\,,
\ee
where $\bar\phi_{\rm UV}$ is Eq.~\eqref{eq:lf} for the UV magnitude of the stars of the LRDs, averaged over each redshift bin. We add the upper limits at $M_{\rm UV}=-22$, with the same form and $\sigma_j=0.3\,$dex, only where the model exceeds them.

\emph{Shared objects.} The four terms are treated as independent, all in the logarithm and with their normalisations. We drop the abundance at $z=4.5$--$4.9$ because it counts the objects of the optical luminosity function. The abundances of Ref.~\cite{Kocevski:2025tft} at $z=5.5$ and $7.5$ come from fields that overlap those of the UV luminosity function of Ref.~\cite{Kokorev:2024kqm}, so the two can share objects. The published data do not allow us to separate them.

\begin{figure*}
    \centering
    \includegraphics[width=\textwidth]{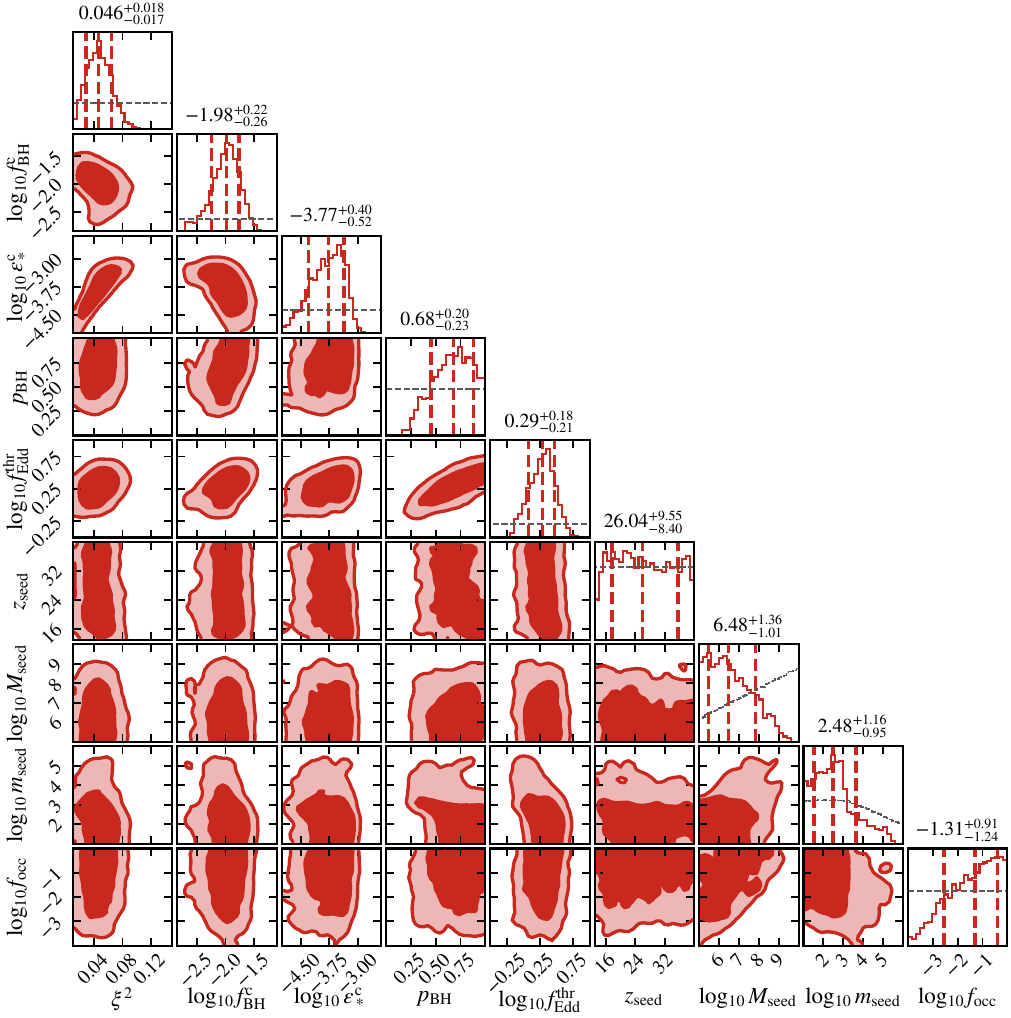}
    \caption{Posterior of the fit of Section~\ref{sec:fit}, drawn with \texttt{corner}~\cite{2016JOSS....1...24F}. Grey dashed lines: the priors of Table~\ref{tab:params}. Contours: $68\%$ and $95\%$. Red dashed lines: the $16$th, $50$th and $84$th percentiles, given above each marginal.}
    \label{fig:corner}
\end{figure*}

\emph{Posterior.} We sample the posterior with \texttt{emcee}~\cite{Foreman-Mackey:2012any}. Fig.~\ref{fig:corner} shows the full posterior of the fit of Section~\ref{sec:fit}.

\clearpage
\bibliographystyle{JHEP}
\bibliography{refs}

\end{document}